\documentclass[twocolumn,twocolappendix]{aastex63}

\usepackage{amsmath,amssymb,bbold,mathrsfs}
\usepackage{textcase}
\usepackage{subfigure}
\usepackage{xcolor}
\usepackage{soul}
\usepackage[nonumberlist,nosuper]{glossaries}
\setacronymstyle{long-short}

\newcommand{\fref}[1]{Fig.~\ref{#1}}
\newcommand{\frefb}[1]{Figure~\ref{#1}}
\newcommand{\frefs}[1]{Figs.~\ref{#1}}

\newacronym{rt}{RT}{radiation transfer}
\newacronym{mhd}{rMHD}{radiation magnetohydrodynamic}
\newacronym{ir}{IR}{infrared}
\newacronym{nlte}{non-LTE}{out of local thermodynamic equilibrium}
\newacronym{prd}{PRD}{partial frequency redistribution}
\newacronym{crd}{CRD}{complete frequency redistribution}
\newacronym{los}{LoS}{line of sight}
\newacronym{fov}{FoV}{field of view}
\newacronym{mrc}{MRC}{maximum relative change}
\newacronym{psf}{PSF}{point spread function}
\newacronym{fwhm}{FWHM}{full width at half maximum}

\shorttitle{Disk-center Polarization in \ion{Ca}{2}}
\shortauthors{del Pino Alem\'an \& Trujillo Bueno}

\begin{document}

\title{The Origin of Disk-center Linear Polarization in the Solar \ion{Ca}{2} Lines}

\author{T.\ del Pino Alem\'an}
\affil{Instituto de Astrof\'{\i}sica de Canarias, E-38205 La Laguna, Tenerife, Spain}
\affil{Departamento de Astrof\'\i sica, Universidad de La Laguna, E-38206 La Laguna, Tenerife, Spain}
\author{J.\ Trujillo Bueno}
\affil{Instituto de Astrof\'{\i}sica de Canarias, E-38205 La Laguna, Tenerife, Spain}
\affil{Departamento de Astrof\'\i sica, Universidad de La Laguna, E-38206 La Laguna, Tenerife, Spain}
\affil{Consejo Superior de Investigaciones Cient\'{\i}ficas, Spain}

\begin{abstract}

We investigate the physical origin of the linear polarization of the \ion{Ca}{2}
resonance and infrared lines at the solar disk center by solving the
three-dimensional (3D) non-LTE problem of polarized radiative transfer in two
recent radiation magnetohydrodynamic models representative of quiet Sun and
enhanced network conditions. The calculations account for atomic level
polarization and the joint action of the Hanle and Zeeman effects. Numerical
experiments selectively suppressing the magnetic field, horizontal macroscopic
velocities, or the Zeeman contribution allow us to disentangle the mechanisms
responsible for the emergent polarization.  We find that the disk-center linear
polarization is predominantly produced by scattering of anisotropic radiation
in the structured 3D atmosphere, with horizontal thermodynamic
inhomogeneities and macroscopic velocities breaking the axial symmetry
of the radiation field and the Hanle effect modifying the resulting polarization. The
transverse Zeeman contribution is small for
\ion{Ca}{2} K but becomes significant for the 8542~\AA\ line in regions with
stronger fields, while the circular polarization is dominated by the Zeeman
effect. We degrade the synthetic 8542~\AA\ Stokes profiles to the spatial and
spectral resolution and polarimetric sensitivity of SCIP aboard
Sunrise~{\sc III} and compare the resulting total circular and linear
polarization maps with observations. The synthetic polarization maps reproduce
key properties of the observations. Our comparison provides strong evidence that
the widespread disk-center linear polarization detected by SCIP is predominantly
produced by scattering processes rather than by the transverse Zeeman effect.
Photon noise introduces a positive bias in the total linear polarization and
must be considered in its quantitative interpretation.

\end{abstract}



\section{Introduction}\label{S-intro}

The polarization produced by the scattering of anisotropic radiation in spectral
lines provides a unique window on the physical conditions and magnetism of
the solar chromosphere. Anisotropic radiative pumping can induce
population imbalances and quantum coherence among the magnetic
sublevels of atomic energy levels, thus producing atomic level
polarization and, consequently, linearly polarized radiation through
selective emission and absorption processes. Magnetic fields modify
such atomic polarization through the Hanle effect and produce
additional linear and circular polarization through the Zeeman
effect. The joint interpretation of scattering polarization and the
Hanle and Zeeman effects therefore provides diagnostic information on
chromospheric magnetic fields over a broad range of field strengths
\citep[e.g.,][]{TrujillodelPino2022}.

The resonance and \gls*{ir} lines of singly ionized calcium are
among the most important spectropolarimetric diagnostics of the solar
chromosphere. In particular, \cite{MansoTrujillo2003}
showed that the scattering polarization of the \ion{Ca}{2} 8542 and
8662~\AA\ lines is dominated by selective absorption processes
caused by atomic polarization of their metastable lower levels. This
``zero-field dichroism'' makes these lines sensitive, through the
Hanle effect, to very weak chromospheric magnetic fields. Subsequent
non-LTE calculations in one-dimensional (1D) semiempirical model
atmospheres quantified the different magnetic sensitivities of the
three lines of the IR triplet and demonstrated their complementary
diagnostic potential \citep{MansoTrujillo2010}. More
recently, \cite{Juanikorenaetal2025} investigated the
magnetic sensitivity of the \ion{Ca}{2} H and K resonance lines and
the \gls*{ir} triplet, accounting for atomic level polarization,
\gls*{prd}, $J$-state interference, and the joint action of the
Hanle and Zeeman effects.

The interpretation of the polarization of chromospheric lines,
however, is intrinsically a multidimensional radiative transfer
problem. In a static, plane-parallel atmosphere, the radiation field
is axially symmetric around the local vertical, strongly constraining
the scattering polarization that can emerge along a disk-center
\gls*{los}. The actual solar chromosphere is highly structured and
dynamic. Horizontal variations of the thermodynamic quantities and
macroscopic velocity fields break the axial symmetry of the radiation
illuminating the atoms and can generate sizable Stokes $Q$ and $U$
signals even at disk center. The magnetic field further modifies the
atomic polarization through the Hanle effect and contributes to the
emergent linear polarization through the transverse Zeeman effect,
while the longitudinal Zeeman effect produces circular polarization.
Consequently, the simultaneous interpretation of Stokes $Q$, $U$,
and $V$ requires accounting for the fundamentally different physical
mechanisms contributing to these polarization signals.

The importance of three-dimensional (3D) symmetry breaking effects
for the \ion{Ca}{2} 8542~\AA\ line was demonstrated by
\cite{StepanTrujillo2016}. Using the PORTA code
\citep{StepanTrujillo2013}, they solved the 3D
non-LTE problem of polarized \gls*{rt} in a
\gls*{mhd} model of an enhanced network region obtained with
the Bifrost code \citep{Carlssonetal2016}. They showed that horizontal
atmospheric inhomogeneities and macroscopic velocities can generate
significant scattering polarization at disk center and that a 1.5D
treatment is generally inadequate for modeling this chromospheric
line. Their calculations also showed that over much of the simulated
\gls*{fov} the linear polarization is controlled by atomic level
polarization and its modification by the Hanle effect, while the
transverse Zeeman effect becomes increasingly important in regions
containing sufficiently strong transverse magnetic fields.

Scattering polarization in the \ion{Ca}{2} \gls*{ir} triplet had
already been observed in quiet regions close to the solar limb
with the Z\"urich Imaging Polarimeter
\citep[ZIMPOL; e.g.,][]{Stenfloetal2000,TrujilloBueno2011}. 
Observational evidence for the disk-center linear polarization
predicted by \cite{StepanTrujillo2016} was subsequently reported
by \cite{Jurcaketal2018}, who observed the \ion{Ca}{2} $8542$~\AA\
line with ZIMPOL in a quiet region near the center of the solar
disk and compared the measured Stokes profiles with those 3D
calculations. Observations with the SOLIS Vector Spectromagnetograph
(VSM) reported by \cite{Harvey2020} later revealed ubiquitous linear
polarization structures in the core of the \ion{Ca}{2} 8542~\AA\ 
line across the solar disk, which they argued to be predominantly
due to scattering polarization outside sunspots and strong plage
regions.

An important development since that investigation has been the
extension of the MURaM \gls*{mhd} code to provide a more realistic
description of the solar chromosphere (MURaM-ChE;
\citealt{Przybylskietal2022}), following approaches previously
implemented in the Bifrost code
\citep{Gudiksenetal2011,CarlssonLeenaarts2012}.  These include
hydrogen ionization outside statistical equilibrium, chromospheric
radiative losses, and radiative transfer accounting for scattering,
enabling a more faithful representation of the chromosphere in
simulations extending from the convection zone to the corona.
Recent MURaM-ChE simulations have produced highly structured and
dynamic chromospheres under both quiet Sun and enhanced network
conditions \citep{Przybylskietal2025}. Of particular relevance to
the present work is the finding that calculations of the emergent
\ion{Ca}{2} 8542~\AA\ intensity in an enhanced network MURaM-ChE
simulation reproduce well the width and overall shape of the
spatially averaged quiet Sun profile \citep{Ondratscheketal2026}.
This improved agreement with observations has been attributed to
the stronger chromospheric dynamics in the MURaM-ChE simulation.
Differences in numerical diffusion, spatial resolution, and
simulation setup may contribute to the different dynamical
properties of the atmospheric models, although their relative
importance remains to be established. These recent 3D chromospheric
models therefore provide a suitable physical basis for investigating
the polarization of the \ion{Ca}{2} lines through full 3D radiative
transfer calculations.

The combination of full 3D polarized radiative transfer calculations
in these advanced chromospheric models with high sensitivity
spectropolarimetric observations now offers new opportunities to
investigate the physical origin of the observed polarization signals.
The Sunrise Chromospheric Infrared spectro-Polarimeter (SCIP;
\citealt{Katsukawaetal2020,Katsukawaetal2026}), flown aboard the
Sunrise~{\sc III} balloon-borne solar observatory
\citep{KorpiLaggetal2025,Solankietal2026}, has obtained high spatial
resolution spectropolarimetric observations in a spectral window
containing the \ion{Ca}{2} 8498 and 8542~\AA\ lines. Of particular
relevance are the observations close to disk center reported by
\cite{Kuboetal2026}. Their \ion{Ca}{2} 8542~\AA\ total circular
polarization (TCP) maps reveal the chromospheric magnetic network and
its extension into the surrounding atmosphere, while their total linear
polarization (TLP) maps show signals not only in and around the network
but also over extended internetwork regions.

Establishing the physical origin of this widespread disk-center
linear polarization is essential for its diagnostic interpretation.
In a 1D axially symmetric atmosphere, forward-scattering linear
polarization requires symmetry breaking by an inclined magnetic
field through the Hanle effect \citep{Trujillo2001,Trujilloetal2002},
whereas in a realistic 3D atmosphere horizontal thermodynamic
inhomogeneities and macroscopic velocity fields naturally break the
axial symmetry of the radiation field and generate scattering polarization
without the need for an inclined magnetic field. Therefore, the detection
of linear polarization close to disk center does not by itself imply that
the signal is generated by the Hanle effect or originates from the
transverse Zeeman effect. At the same time, circular polarization provides
complementary information because it is primarily produced by the
longitudinal Zeeman effect. A joint comparison of observed and calculated
linear and circular polarization can thus help distinguish the physical
mechanisms and magnetic structures responsible for the chromospheric
polarization.

A meaningful comparison with observations must also account for
instrumental degradation and photon noise. Spatial and spectral
degradation can reduce the intrinsic polarization amplitudes through
cancellation of signals having different signs within a resolution
element, while noise affects their detectability and statistical
properties. This is particularly relevant for the TLP, which is a
positive-definite quantity constructed from the quadratic combination
of Stokes $Q$ and $U$ and is therefore positively biased by noise.

In this paper, we investigate the physical origin and predicted observability of
the disk-center linear polarization of the \ion{Ca}{2} resonance doublet
and \gls*{ir} triplet. We solve the 3D non-LTE polarized radiative
transfer problem with PORTA in snapshots from two MURaM-ChE \gls*{mhd}
models representative of quiet Sun and enhanced network conditions. The
calculations account for atomic level polarization and the joint
action of the Hanle and Zeeman effects and provide the emergent Stokes
$I$, $Q$, $U$, and $V$ profiles. We complement the full calculations
with numerical experiments in which we selectively suppress the
magnetic field, the horizontal components of the macroscopic velocity,
or the Zeeman contribution to the emergent polarization. These
experiments allow us to disentangle the roles of 3D symmetry breaking,
macroscopic velocities, the Hanle effect, and the Zeeman effect in
producing the emergent polarization.

A central objective of this work is to establish the physical origin
of the widespread linear polarization observed by SCIP in
\ion{Ca}{2} 8542~\AA\ near disk center. To this end, we degrade the
synthetic Stokes profiles according to the spatial and spectral
properties and polarimetric noise representative of SCIP and
construct the same total circular and linear polarization observables
used by \cite{Kuboetal2026}. By combining this forward modeling with
these numerical experiments, we show that the widespread linear
polarization detected by SCIP is predominantly produced by the
scattering of anisotropic radiation within the three-dimensionally
structured solar atmosphere. The magnetic field modifies this polarization
through the Hanle effect and provides an additional transverse Zeeman
contribution that becomes increasingly important in regions with
stronger field, while the circular polarization is dominated by
the Zeeman effect.


\section{Atmospheric models and forward modeling} \label{S-model}

We solve the \gls*{rt} problem for the \ion{Ca}{2} resonance doublet and \gls*{ir}
triplet using the PORTA\footnote{The code is publicly available at \\
\url{https://gitlab.com/polmag/PORTA}.} code \citep{StepanTrujillo2013}
in snapshots from two model atmospheres obtained with the
MURaM-ChE\footnote{Max Planck Institute for Solar System Research/University of
Chicago Radiation Magneto-hydrodynamics with the chromospheric extension.} code
\citep{Przybylskietal2022}. One model represents quiet Sun conditions
(hereafter, QS model), while the other represents an enhanced network region
(hereafter, EN model).


\subsection{Atmospheric models} \label{SS-model}

The QS model is the same as that presented in \cite{Przybylskietal2025}. It has
a spatial domain of $12\times12\times18$~Mm$^3$, extending vertically
from $-6.6$ to $11.4$~Mm relative to the visible solar surface. The domain is
sampled on a $512\times512\times900$ spatial grid, with horizontal and vertical
resolutions of $23.4375$ and $20$~km, respectively. The EN model is the same
as that presented in \cite{Ondratscheketal2024}. It has a spatial domain of
$24\times24\times24$~Mm$^3$, extending vertically from $-7$ to $17$~Mm
relative to the visible solar surface. The native model is sampled on a
$1024\times1024\times1200$ spatial grid, with horizontal and vertical
resolutions of $23.4375$ and $20$~km, respectively. We refer to the
original papers for further details on the setup of the simulations.

Solving the 3D \gls*{rt} problem accounting for atomic polarization requires
substantial computational and memory resources. To make these calculations
feasible, we neglect density matrix and radiation field tensor components with
rank larger than $2$ \citep[e.g.,][]{TrujilloManso1999}, as well as atomic
orientation (rank $1$ components), which is not expected to contribute
significantly to the emergent polarization under typical solar atmospheric
conditions \citep[e.g.,][]{MansoTrujillo2003}. These simplifications are
expected to provide a very good approximation for the linear polarization
signals investigated in this work, while substantially reducing the
computational cost. Nevertheless, the memory requirements of the 3D problem
remain too large to retain the native horizontal resolution of the EN model.
We therefore reduced the number of horizontal grid points by a factor of two
in each direction, from $1024\times1024$ to $512\times512$, resulting in a
horizontal grid spacing of $46.875$~km. Further details on the memory
requirements of these calculations are given in Appendix~\ref{A-memory}. 


\subsection{Forward modeling} \label{SS-forward}

The multilevel module of PORTA requires the specification of the ionization
balance (the number density of the \ion{Ca}{2} ion), the damping parameter,
the de-excitation collisional rates, the depolarizing collisional rates, and
the absorptivity and emissivity of the continuum at each spatial grid point.
Moreover, the vertical extension of both atmospheric models is much larger
than the region relevant to the formation of the \ion{Ca}{2} lines. To calculate
the required quantities and determine the vertical extension of the final
models, we used the HanleRT\footnote{The code is publicly available at \\
\url{https://gitlab.com/TdPA/hanlert-tic}.} code
\citep{delPinoetal2016,hanlerttic2026} as described below.

The number densities of hydrogen in each of the first six principal
levels, as well as those of protons, H$^-$, and electrons, were provided
with the \gls*{mhd} models. The QS model also included the continuum
optical depth scale, while for the EN model it was calculated with HanleRT
using the provided hydrogen and electron number densities. We solved the
\gls*{nlte} \gls*{rt} problem with \gls*{prd} and without polarization
column by column. We considered the six-level atomic model (five
\ion{Ca}{2} levels and one \ion{Ca}{3} level) described in
\cite{Juanikorenaetal2025}. To reduce the computational cost and improve
the stability of the iterative process, these calculations were restricted
in vertical extent as detailed in Appendix~\ref{A-zcut}. The horizontal
velocity components were neglected in these column-by-column calculations.
The resulting 1D \gls*{rt} calculations provide the population balance for
the specified atomic model, the derived quantities required by PORTA listed
above, and the height at which the optical depth reaches unity for each
spatial pixel and wavelength.

The isotopic splitting of the \ion{Ca}{2} \gls*{ir} lines is not included in
the present 3D polarized radiative transfer calculations because of
the substantial additional computational cost. The consequences of this
approximation for the synthetic intensity profiles are discussed in
Section~\ref{SS-emergent}.

\begin{figure}[htp]
\centering
\includegraphics[width=.49\textwidth]{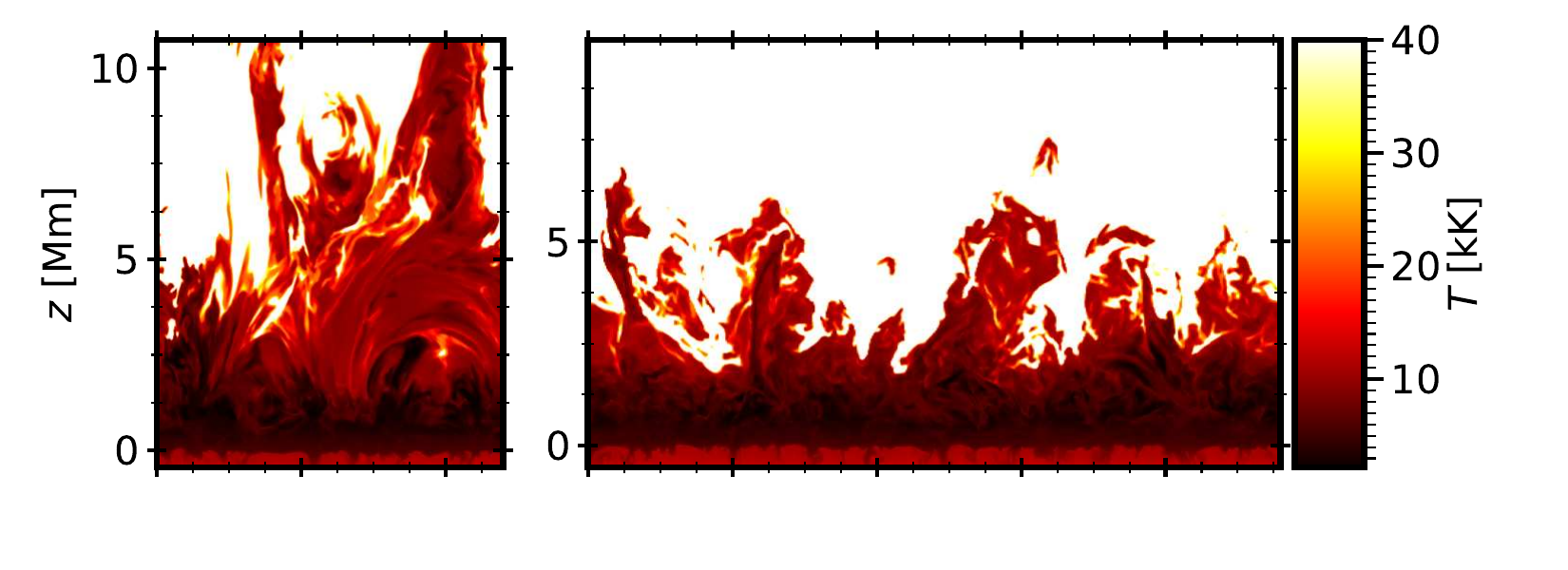}\\
\vspace{-15pt}
\includegraphics[width=.49\textwidth]{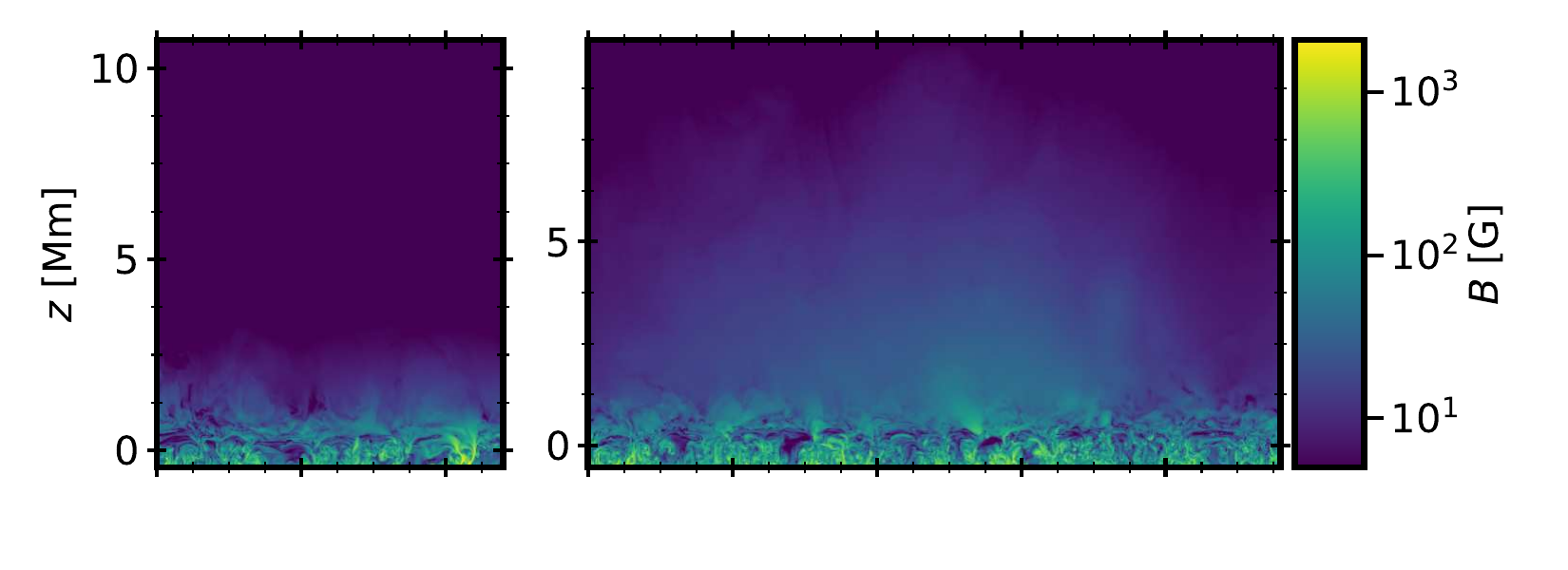}\\
\vspace{-15pt}
\includegraphics[width=.49\textwidth]{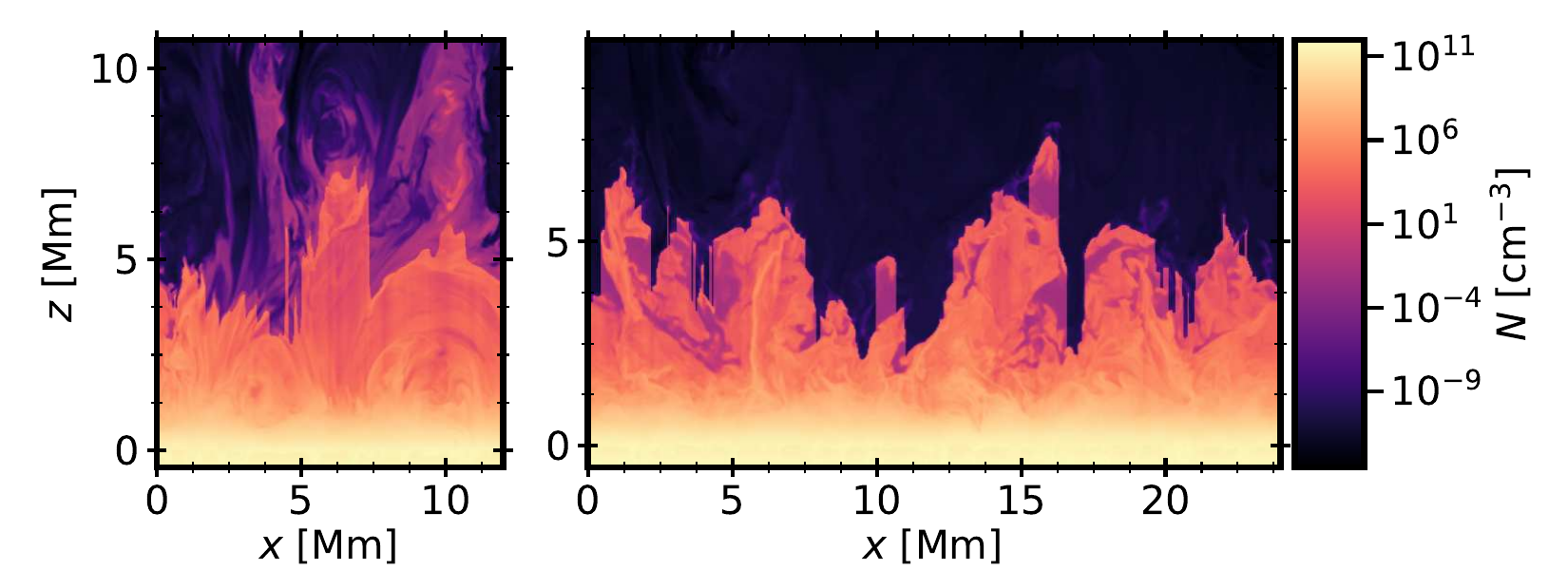}
\caption{Vertical cut along the $X$ axis at the center of the $Y$
dimension of the QS (left column) and EN (right column) models,
showing the temperature (top row), magnetic field strength (middle
row), and \ion{Ca}{2} number density (bottom row). The temperature is
clipped above 40\,000~K, and the magnetic field strength is clipped
below 5~G. Note that the temperature and magnetic field strength
are model parameters, whereas the \ion{Ca}{2} number density is
calculated from the model.}
\label{F-model-cut}
\end{figure}

\frefb{F-model-cut} shows vertical cuts of the temperature, magnetic
field strength, and \ion{Ca}{2} number density in both models. The
transition between chromospheric and coronal temperatures has a highly
complex structure. Particularly in the EN model, some columns contain
relatively cool plasma embedded between hotter regions (e.g., at
$X\sim16$~Mm). The corresponding \ion{Ca}{2} number density maps show
vertically extended enhancements below these structures.
These features are artifacts of calculating the ionization balance
column by column. A full 3D treatment would include horizontal
radiative transfer from the surrounding hot plasma, increasing the
ionization of calcium and reducing these artificial enhancements.
Their \ion{Ca}{2} number densities are, however, relatively small
(of order tens of atoms per cm$^{-3}$). This illustrates one of the
limitations of the column-by-column calculation used to determine the
ionization balance.

After these plasma model quantities have been obtained,
we use the multilevel module of PORTA to solve the 3D
\gls*{rt} problem accounting for atomic polarization and the joint
action of the Hanle and Zeeman effects. The Zeeman splitting is
neglected during the iterative calculation of the self-consistent
multipolar components of the atomic density matrix. Once convergence
is achieved, the Zeeman effect can be included in the formal solution
used to calculate the emergent Stokes profiles along any desired
\gls*{los}.

The calculations were performed under the \gls*{crd} approximation.
While this is a very good approximation for the IR triplet
\citep{Juanikorenaetal2025}, it is well known that \gls*{prd} effects
are important for the \ion{Ca}{2} H and K lines \citep{Uitenbroek2001}.
At present, solving the full 3D polarized \gls*{rt} problem with
\gls*{prd} in \gls*{mhd} models of the size considered here remains
computationally prohibitive, although significant progress has recently
been made toward this goal \citep{Benedusietal2023,Benedusietal2026}.
Therefore, for the \ion{Ca}{2} H and K lines, the \gls*{crd} solution
should be regarded only as an estimate of the Stokes profiles in
the line core \citep{TrujillodelPino2022}. Further
details on the numerical discretization and computational requirements
of the 3D calculations are given in Appendix~\ref{A-quad_time}.

In addition to the QS and EN models described above, we solved the
iterative problem for the same models after either setting the
magnetic field to zero or suppressing the horizontal components
of the macroscopic velocity. These numerical experiments allow us to
isolate the contributions of the different physical mechanisms to the
emergent linear polarization. We calculated the emergent polarization
for $10$ equally spaced \gls*{los} inclinations between
$\mu=\cos{\theta}=0.1$ and $1.0$, where $\theta$ is the heliocentric
angle; in this work, however, we focus on the disk-center \gls*{los}.

In Section~\ref{SS-SCIP}, we compare our synthetic polarization with
the observations reported by \cite{Kuboetal2026}. To construct
contours analogous to those used in their analysis, we also synthesize
the emergent Stokes profiles of the \ion{Fe}{1} 8468~\AA\ line.
Assuming LTE, we calculate these profiles column by column with
HanleRT, using the relevant atomic data from the Kurucz line lists
\citep{Kurucz2011}.


\vspace{24pt}
\section{Results}

In Section~\ref{SS-emergent} we show and describe the intensity and polarization
obtained by solving the 3D \gls*{rt} problem with polarization in the
atmospheric models described in Section~\ref{SS-model}. In
Section~\ref{SS-cases} we investigate the physical origin of the linear
polarization signals calculated in the QS and EN models through numerical
experiments in which we selectively suppress different physical ingredients
that can contribute to the emergent linear polarization. In
Section~\ref{SS-SCIP} we degrade our synthetic Stokes profiles to account for
the spatial and spectral resolution, as well as the photon noise,
representative of the SCIP observations, and investigate which polarization
signals remain observable.


\subsection{Emergent Stokes parameters}\label{SS-emergent}

\begin{figure}[htp]
\centering
\includegraphics[width=.45\textwidth]{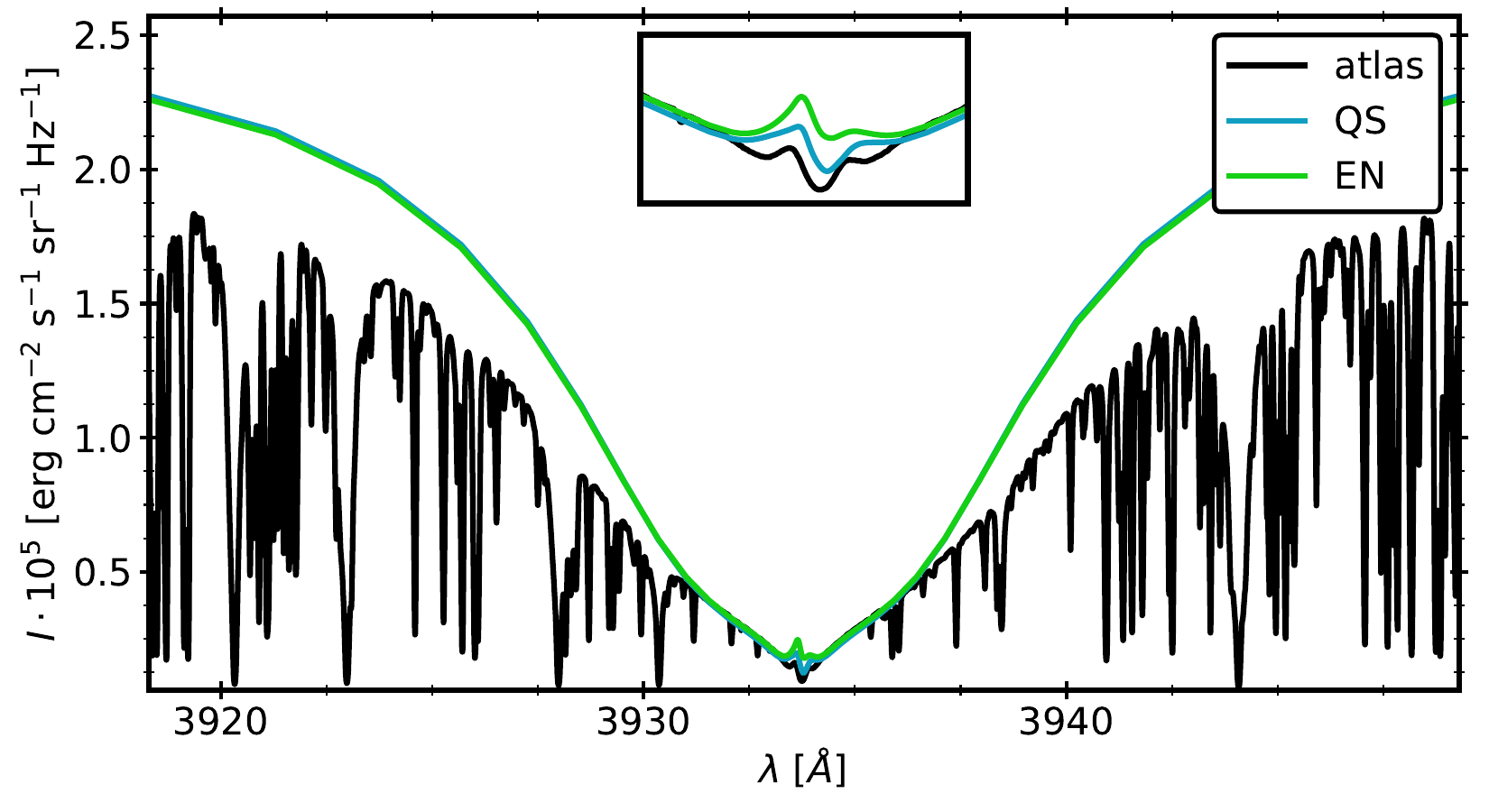}\\
\includegraphics[width=.45\textwidth]{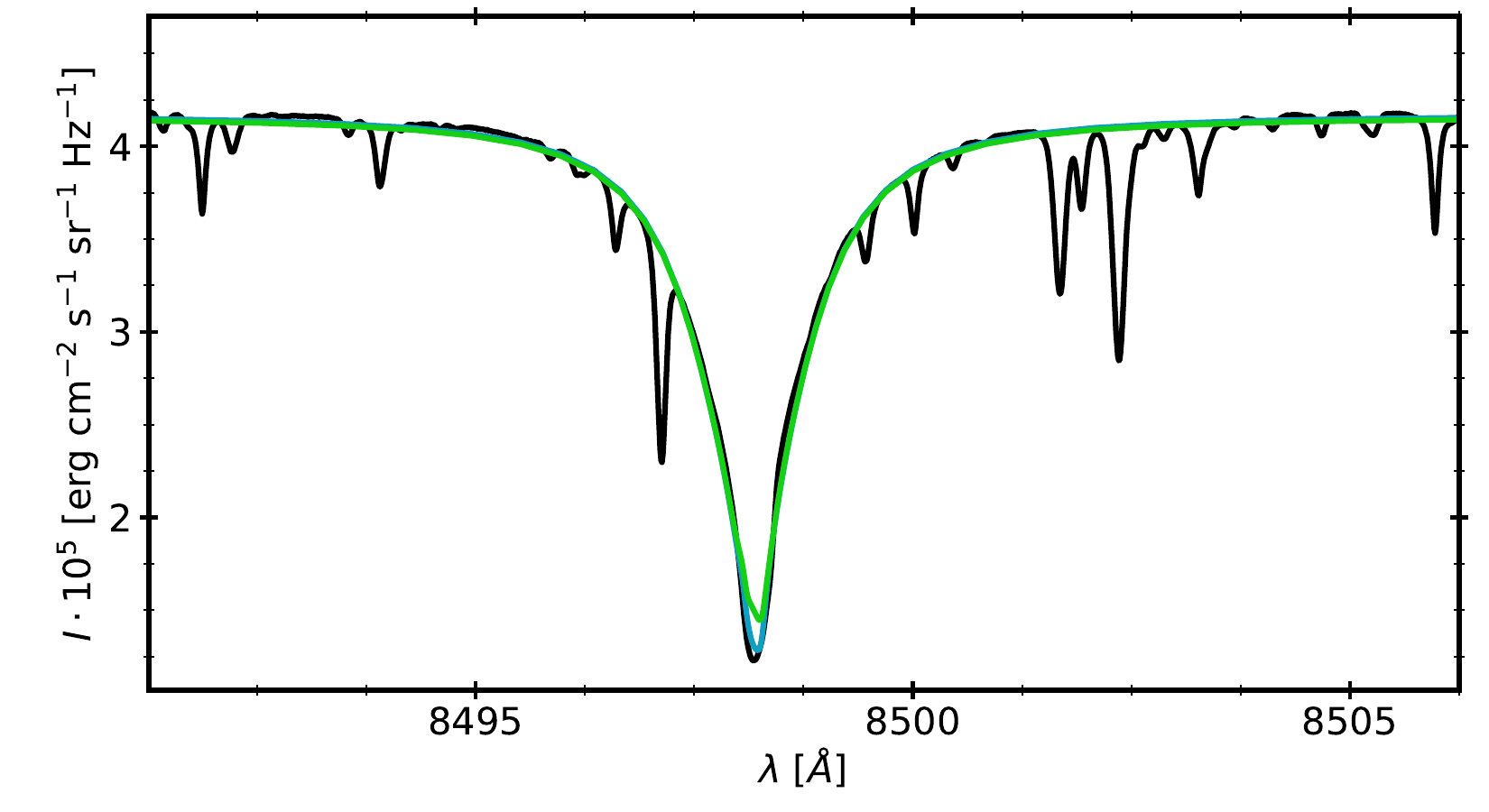}\\
\includegraphics[width=.45\textwidth]{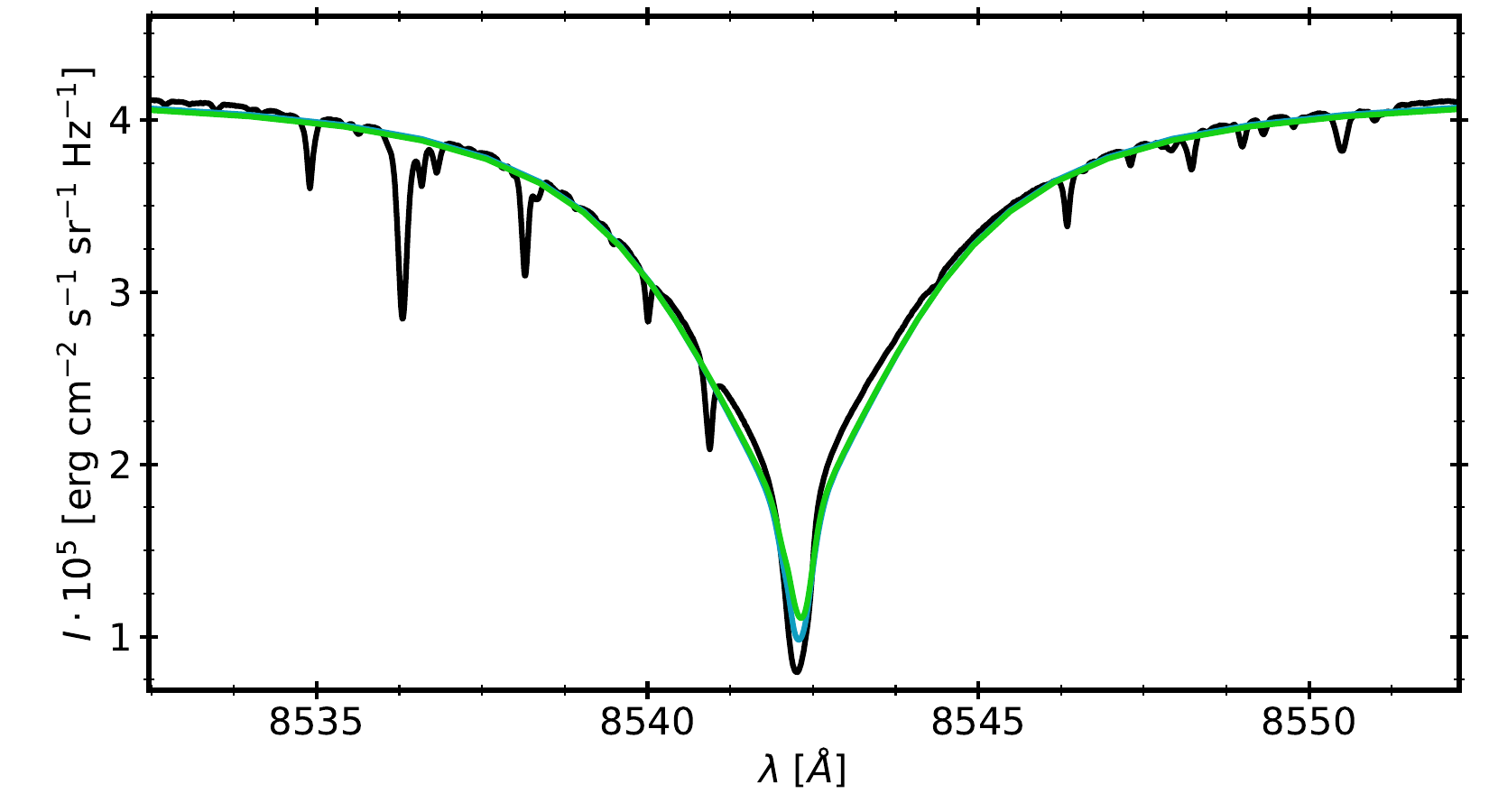}
\caption{Intensity profiles from the HelioSpectrotron 5000 atlas
(\citealt{Pietrow2026}; black curve) and the spatially averaged
synthetic profiles for the QS (blue curve) and EN (green curve)
models for the \ion{Ca}{2} K (top panel), 8498~\AA\ (middle panel),
and 8542~\AA\ (bottom panel) lines. The inset in the top panel
shows an enlargement of the line core region. We do not show the
H and 8662~\AA\ lines because their behavior is similar to that
of the K and 8542~\AA\ lines, respectively.}
\label{F-meanI}
\end{figure}

\begin{figure}[htp]
\centering
\includegraphics[width=.45\textwidth]{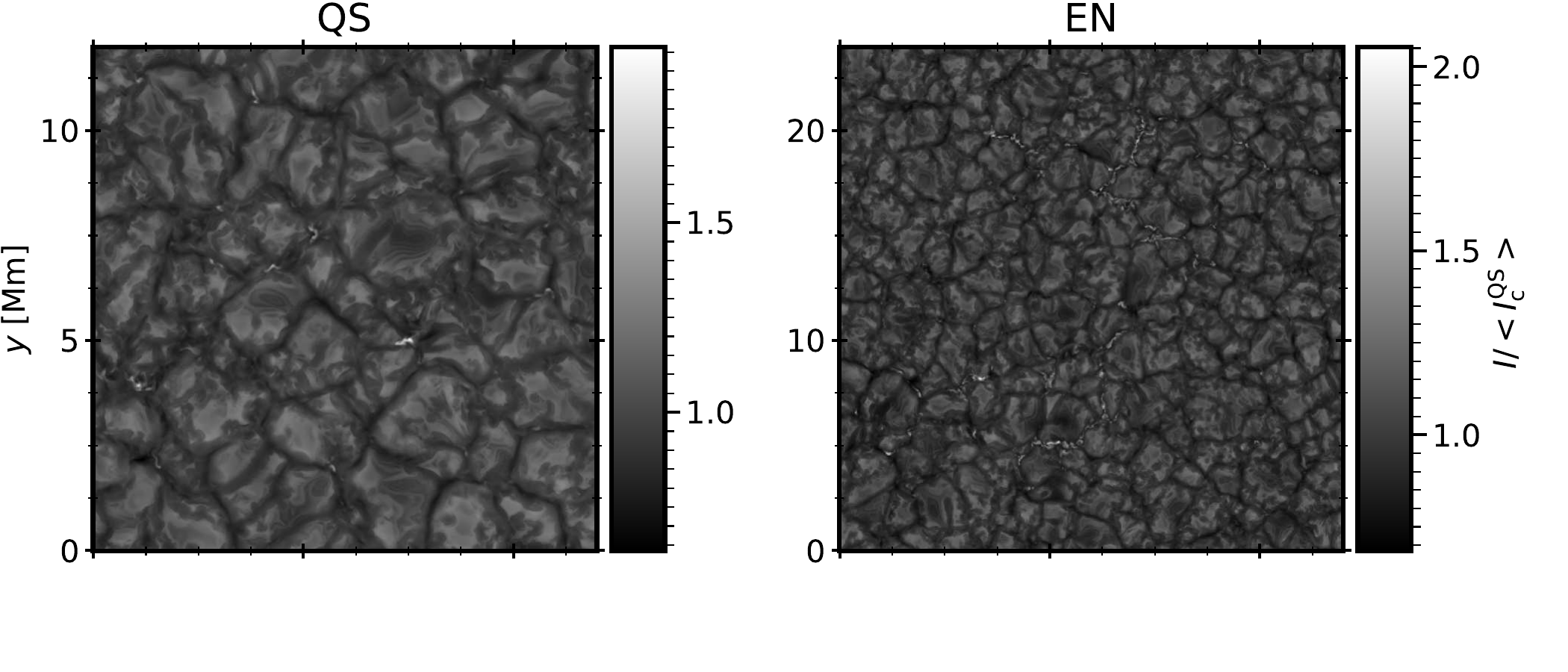}\\
\vspace{-16pt}
\includegraphics[width=.45\textwidth]{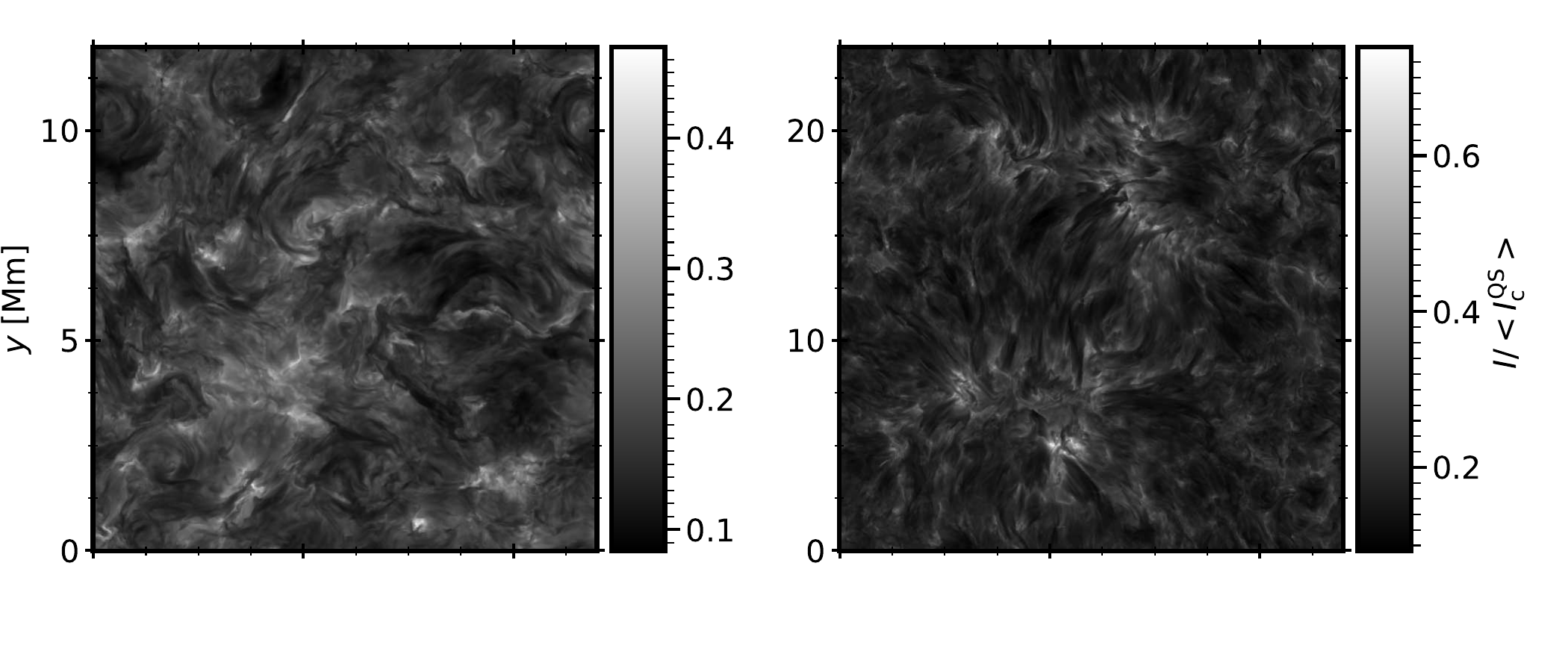}\\
\vspace{-16pt}
\includegraphics[width=.45\textwidth]{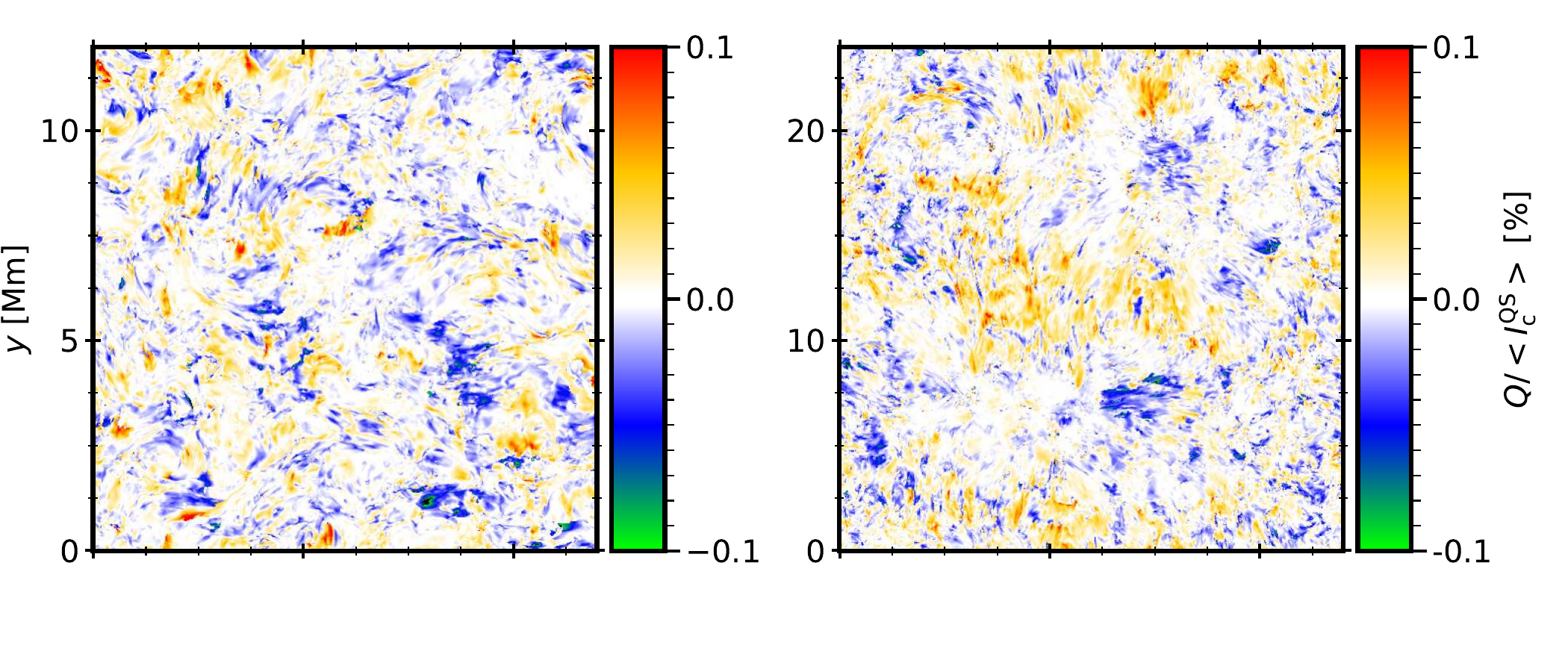}\\
\vspace{-16pt}
\includegraphics[width=.45\textwidth]{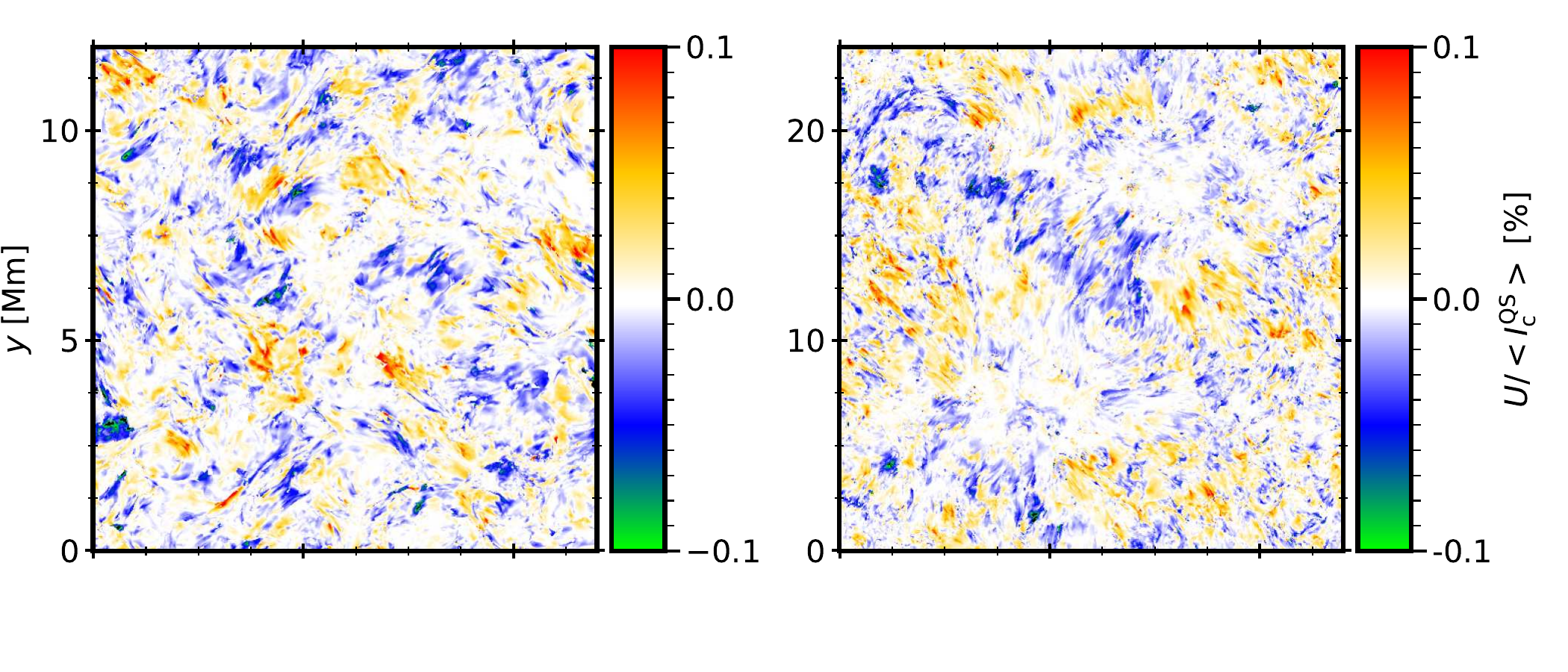}\\
\vspace{-16pt}
\includegraphics[width=.45\textwidth]{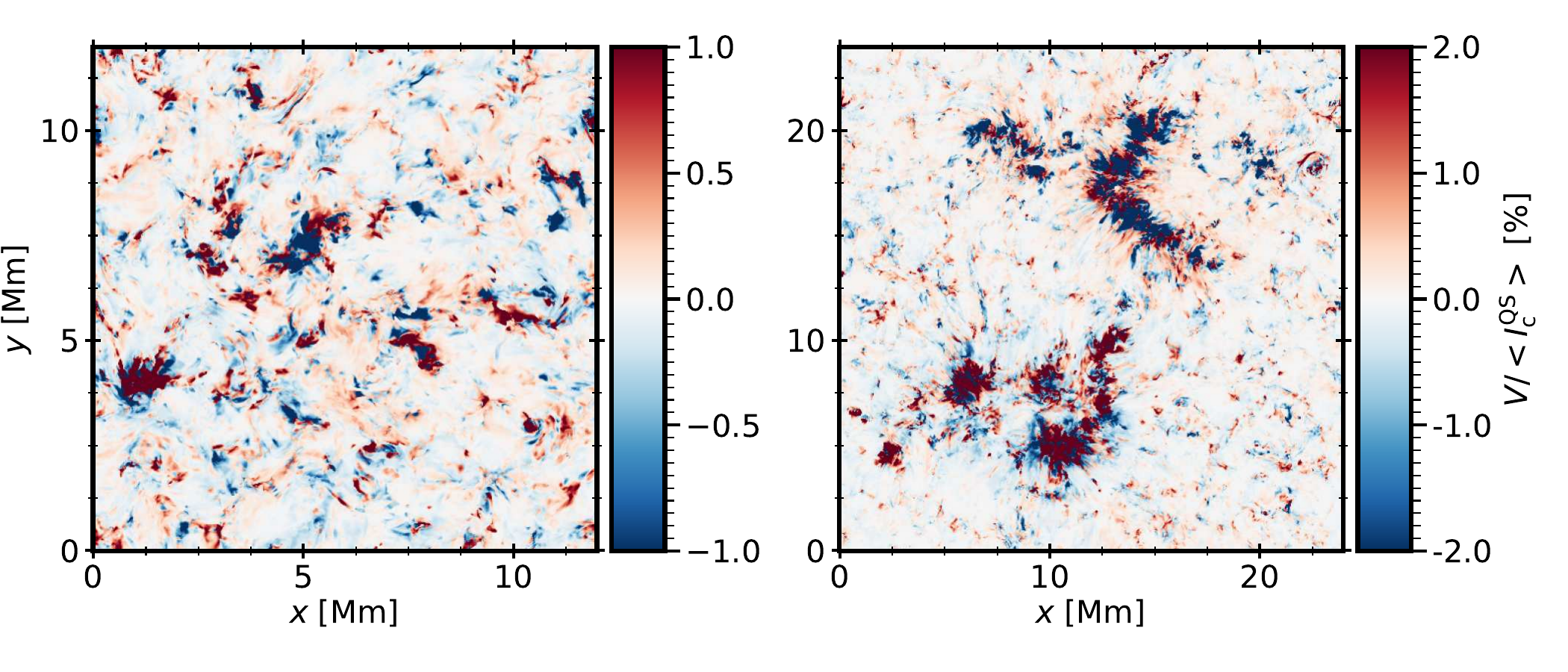}
\caption{Disk-center emergent intensity maps at the continuum at
$8534$~\AA\ (first row) and at the wavelength of minimum intensity
of the 8542~\AA\ line at each pixel (second row), disk-center
emergent Stokes $Q$ (third row) and $U$ (fourth row) maps at the
wavelength of minimum intensity at each pixel, and disk-center
emergent Stokes $V$ (fifth row) at the wavelength of maximum
absolute Stokes $V$ on the blue side of the theoretical line
center. The left (right) column shows the disk-center emergent
Stokes parameters for the QS (EN) model. All quantities are
normalized to the average intensity at the continuum at $8534$~\AA\
in the QS model. The polarization values have been clipped to
improve the visualization of the weaker signals. The reference
direction for positive Stokes $Q$ is along the $y$ axis. Note
the different spatial scales of the QS and EN models, as well
as the different Stokes $V$ scales in the bottom row.}
\label{F-maps_fullres}
\end{figure}

\begin{figure}[htp]
\centering
\includegraphics[width=.45\textwidth]{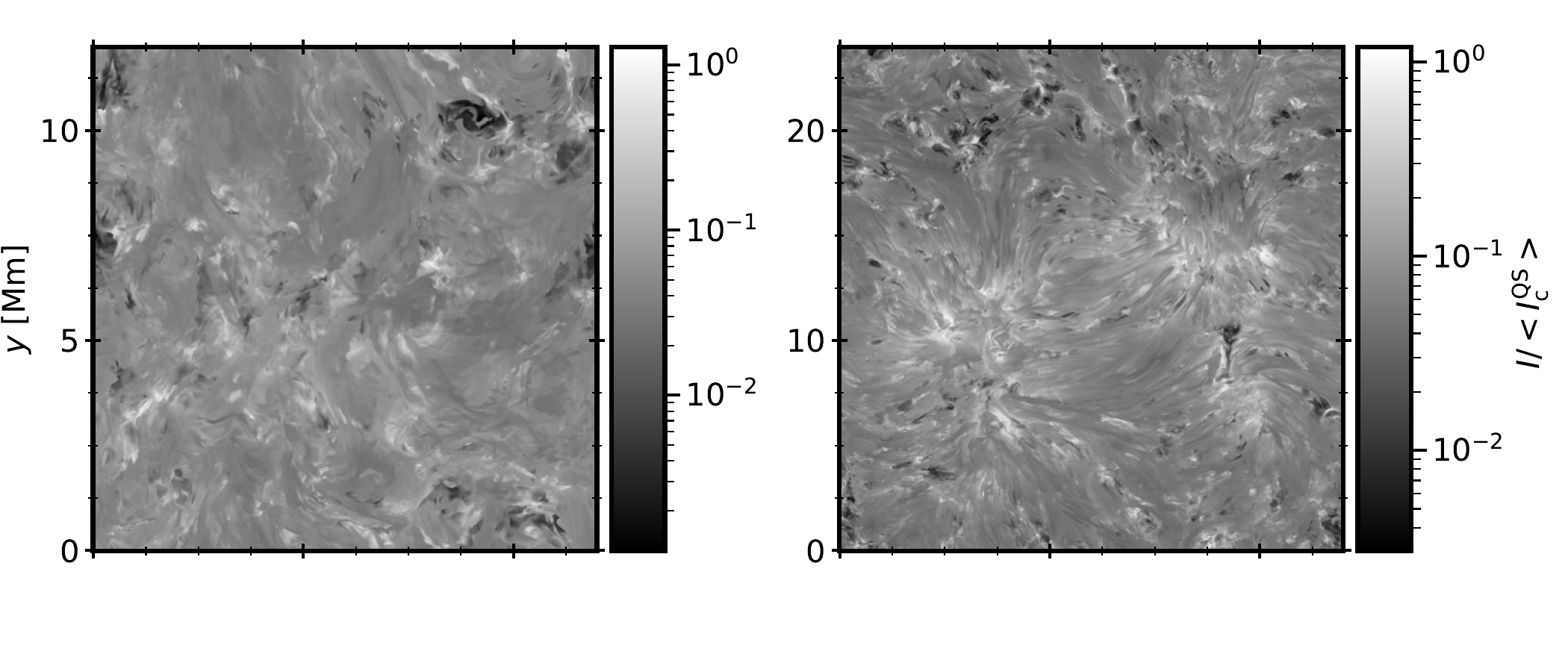}\\
\vspace{-16pt}
\includegraphics[width=.45\textwidth]{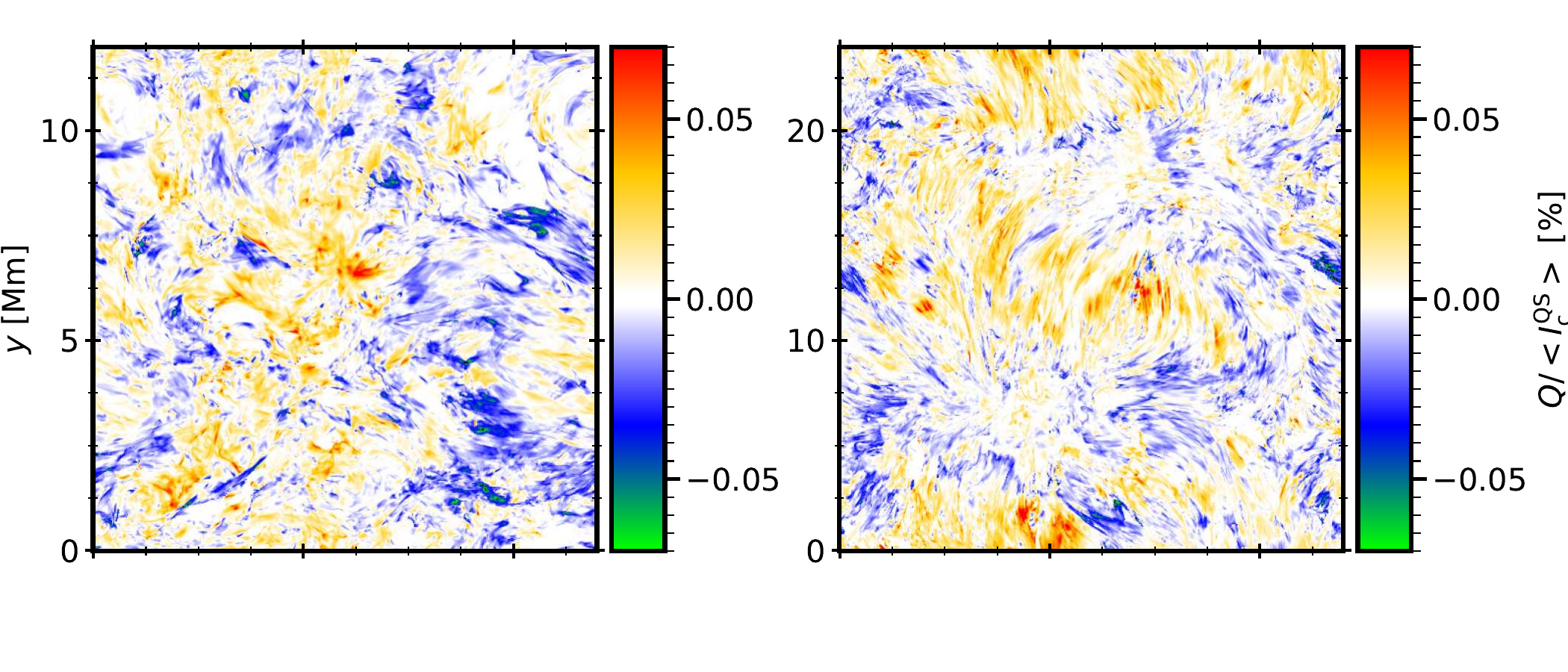}\\
\vspace{-16pt}
\includegraphics[width=.45\textwidth]{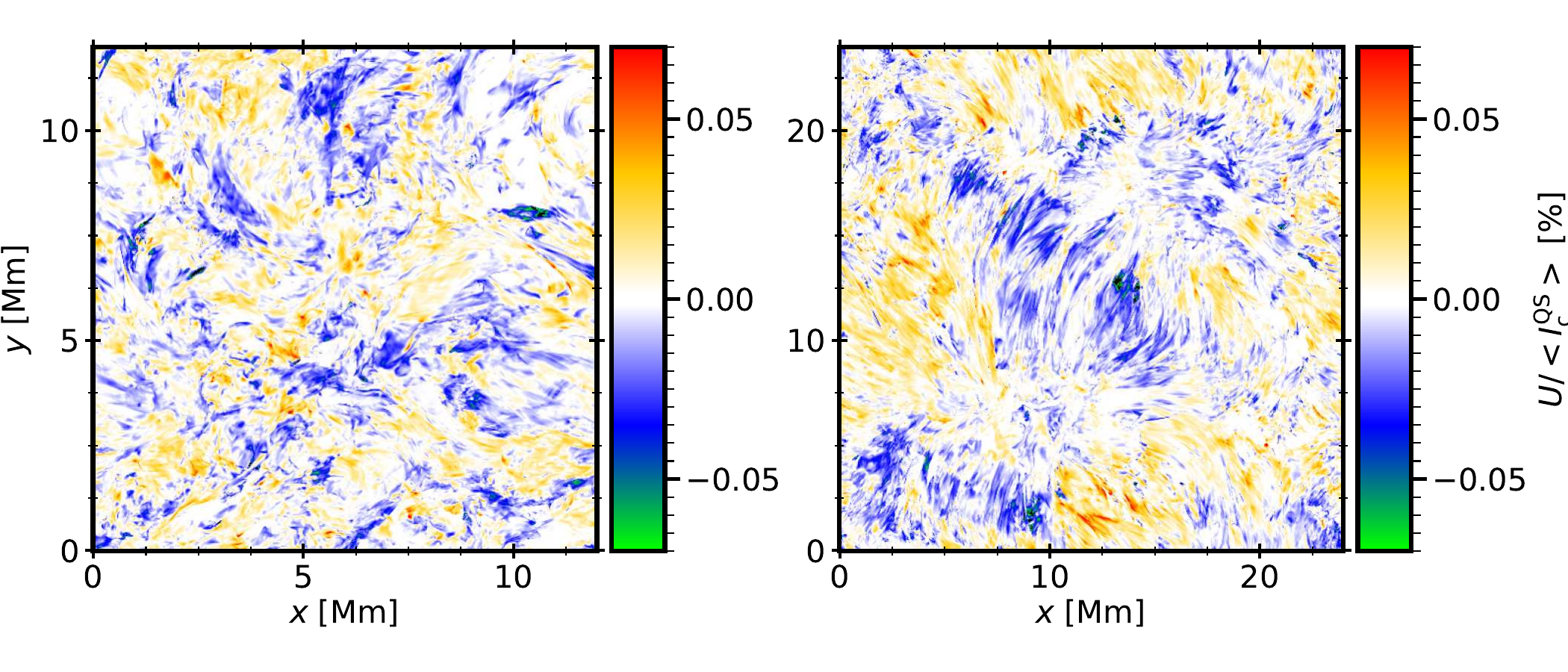}
\caption{Disk-center emergent intensity (top row), Stokes $Q$
(middle row), and Stokes $U$ (bottom row) maps at the wavelength
of minimum spatially averaged intensity of the \ion{Ca}{2} K line
for the QS and EN models. The left (right) column corresponds to
the QS (EN) model. All quantities are normalized to the average
intensity at the continuum at $3919.3$~\AA\ in the QS model. The
polarization values have been clipped to improve the visualization
of the weaker signals. The reference direction for positive Stokes
$Q$ is along the $y$ axis. Note the different spatial scales of
the QS and EN models, and that the intensity scale is logarithmic
to enhance the contrast.}
\label{F-maps_K_fullres}
\end{figure}

\frefb{F-meanI} shows the emergent intensity at disk center, averaged
over the whole \gls*{fov} for both models, together with the data
from the HelioSpectrotron 5000 atlas \citep{Pietrow2026} in absolute
intensity units. For the K line (top panel) it is clear that our
calculation lacks opacity in the middle and far wings because of the
large number of spectral lines contributing in these wavelength regions.
In the part of the spectral range dominated by the \ion{Ca}{2} opacity,
the agreement is good outside the nearby wings (see the inset in the
top panel). Differences around the line center region are expected
because the present calculations were performed under the \gls*{crd}
approximation.

The spatially averaged synthetic K profiles are noticeably more
asymmetric than the atlas profile, particularly for the EN model.
In individual spatial pixels, the relative amplitudes of the peaks,
often dubbed K$_{2{\rm v}}$ and K$_{2{\rm r}}$, are related to the
velocity gradients along the \gls*{los} \citep{Bjorgenetal2018}.
The stronger asymmetry of the spatially averaged synthetic profiles
therefore indicates an asymmetric distribution of the atmospheric
conditions and velocity gradients in the particular snapshots
considered here. Given that only one snapshot of each MURaM-ChE
simulation is analyzed, we do not attach general significance to
this difference.

The 8498~\AA\ line (middle panel) shows good agreement with the atlas
for the QS model. For the 8542~\AA\ line (bottom panel) the synthetic
profiles show less absorption for both models and excess intensity in
the middle-to-far wings. In particular, the calculations of
\cite{Ondratscheketal2026} differ from ours in that regard despite
their use of the same EN atmosphere considered here. The
two calculations differ in their radiative transfer treatment,
including the full 3D transfer considered here, and horizontal radiative
transfer may contribute to the difference
\citep[e.g.,][]{delaCruzetal2012}. A direct attribution of the
difference to a single effect is therefore not straightforward.
For comparison, \cite{StepanTrujillo2016} found that the Doppler
core of their spatially averaged synthetic 8542~\AA\ intensity
profile at disk center was substantially narrower than observed,
while the line-center depths were similar. The improved agreement
of the chromospheric line widths obtained with MURaM-ChE
atmospheric models has also been reported by \cite{Ondratscheketal2026}.
\cite{Ondratscheketal2026} also showed that accounting for the
isotopic splitting of the \ion{Ca}{2} IR lines improves the agreement
with the observed 8542~\AA\ intensity profile, particularly its line
asymmetry. As noted in Section~\ref{SS-forward}, isotopic splitting is
not included in our 3D polarized radiative transfer calculations because
of its substantial additional computational cost.

\frefb{F-maps_fullres} shows maps of the Stokes parameters emerging
at disk center at selected wavelengths of the 8542~\AA\ line. The
continuum intensity (first row) shows the photospheric granulation
pattern. The spatial map of the minimum intensity value
(second row), which approximately tracks the
Doppler-shifted core of the 8542~\AA\ line, reveals the fibrillar
structure typical of chromospheric observations. For the EN model
(right column), these fibrils trace the structure of the large-scale
magnetic loop in the simulation box, while in the QS model (left
column) the fibrils show a more irregular spatial distribution.
The same structuring is apparent in the Stokes $Q$ and $U$ maps
at the location of the intensity minimum of the 8542~\AA\
line (third and fourth rows).

The circular polarization (fifth row) shows a markedly different
behavior. In the QS model, the strongest signals are associated
with the magnetic concentrations, which are predominantly located
in intergranular regions, and both polarities are present
throughout the \gls*{fov}. In the EN model the two footpoints of
the large-scale magnetic loop are clearly visible. From the
Stokes $V$ values displayed in the figure, it may seem that the
footpoints of the loop have mixed polarities. However, this
apparent mixing results in part from the complex spectral profiles
produced by the strong gradients of velocity and magnetic field
in the model atmosphere. These gradients can generate multi-lobed
Stokes $V$ profiles, so the wavelength of maximum absolute
Stokes $V$ does not necessarily have the sign expected from a
simpler antisymmetric profile. A related behavior can be seen in
Fig.~5 of \cite{Jurcaketal2018}, although a different criterion
was used there to select the wavelength.

For the sake of brevity, we do not show equivalent
maps for the 8498~\AA\ and 8662~\AA\ lines. The 8662~\AA\ line
behaves similarly to the 8542~\AA\ line. The 8498~\AA\ line
produces weaker scattering polarization signals
\citep{MansoTrujillo2003,MansoTrujillo2010}, which dominate in the
QS model and over most of the \gls*{fov} in the EN model. This line
is also more sensitive to the thermal structure of the atmosphere,
resulting in weaker linear polarization signals with a spatial
pattern that is similar, although not identical, to that of the
8542~\AA\ line.

\frefb{F-maps_K_fullres} shows maps of the disk-center intensity and
linear polarization at the wavelength corresponding to the minimum of
the spatially averaged intensity profile for the K line.
We use a fixed wavelength because, on a pixel-by-pixel basis, the
minimum intensity does not necessarily correspond to the K line core.
We do not present the Stokes $V$ maps for the H and K lines because they
show a similar structure to that in \fref{F-maps_fullres}, but with
weaker signals due to the shorter wavelength and their formation at
greater chromospheric heights, where the magnetic field is generally
weaker.

Likewise, the H line has no intrinsic scattering polarization because
its transition has total angular momenta $J_\ell=1/2$ and $J_u=1/2$,
while its Zeeman-induced linear polarization is relatively weak. The K
line intensity map (top row) has a larger dynamic range than that of
the 8542~\AA\ line. For the EN model the intensity shows the fibrillar
structure associated with the bipolar magnetic region. These fibrillar
structures are even more conspicuous in the linear polarization.


\subsection{The role of the magnetic and velocity fields on the linear
            polarization}\label{SS-cases}

\begin{figure*}[htp]
\centering
\includegraphics[width=.95\textwidth]{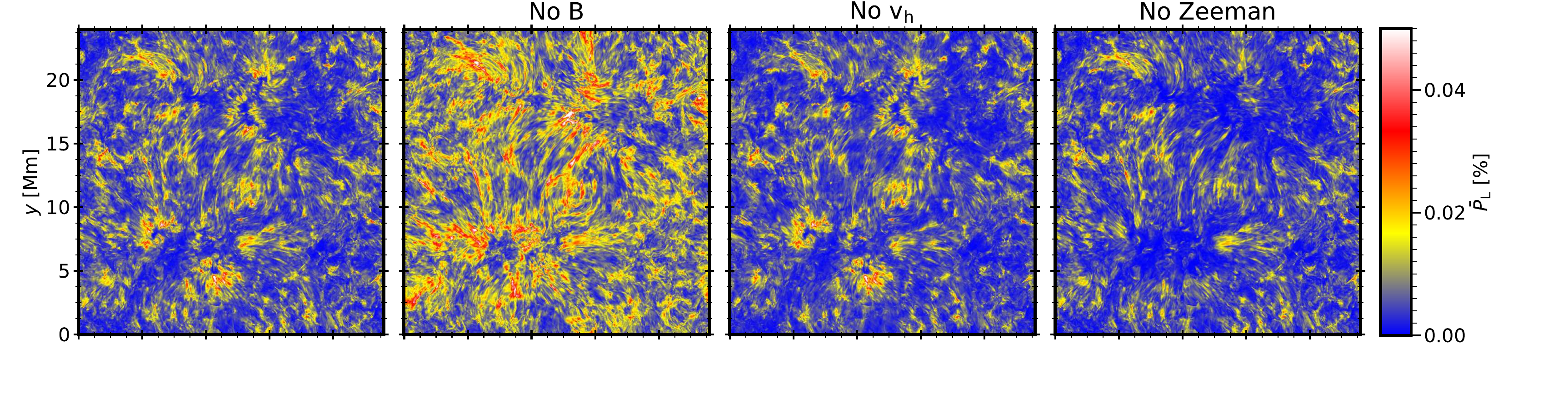}\\
\vspace{-21pt}
\includegraphics[width=.95\textwidth]{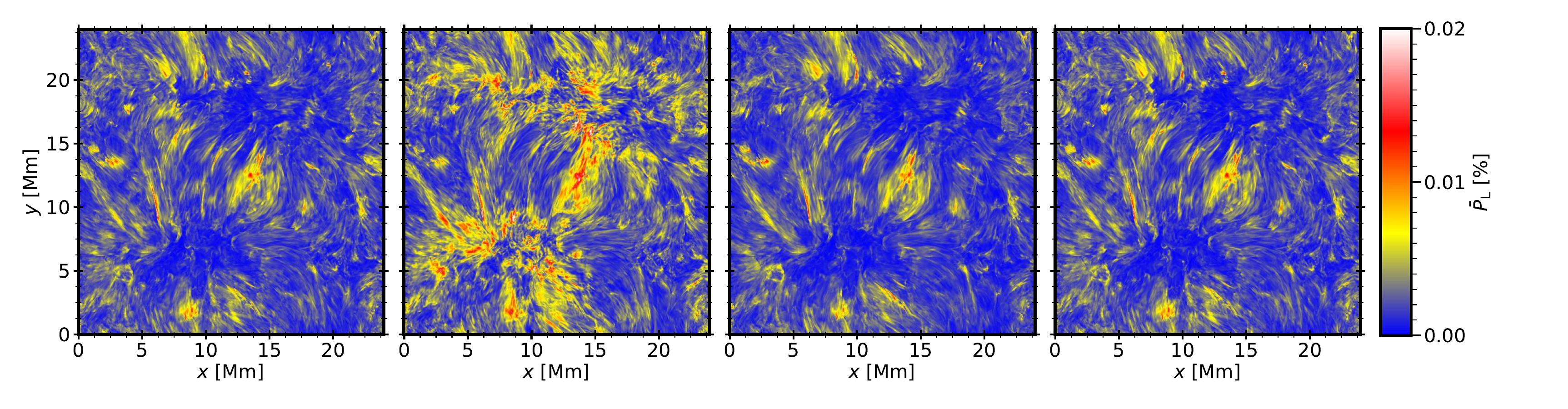}
\caption{Disk-center emergent wavelength-integrated total linear
polarization $\bar{P}_{\rm L}$ maps for the 8542~\AA\ line (first row)
and the \ion{Ca}{2} K line (bottom row) in the EN model, normalized
to the average continuum intensity at $8534$~\AA\ and $3919.3$~\AA,
respectively. The first column shows the result for the original
model. The second column shows the result when the magnetic field
is set to zero throughout the \gls*{rt} calculation. The third
column shows the result when the horizontal components of the
velocity vector are set to zero. The fourth column shows the result
when the Zeeman contribution to the emergent linear polarization
is suppressed. The polarization values have been clipped to improve
the visualization of the weaker signals.}
\label{F-maps_cases}
\end{figure*}

\begin{figure*}[htp]
\centering
\includegraphics[width=.49\textwidth]{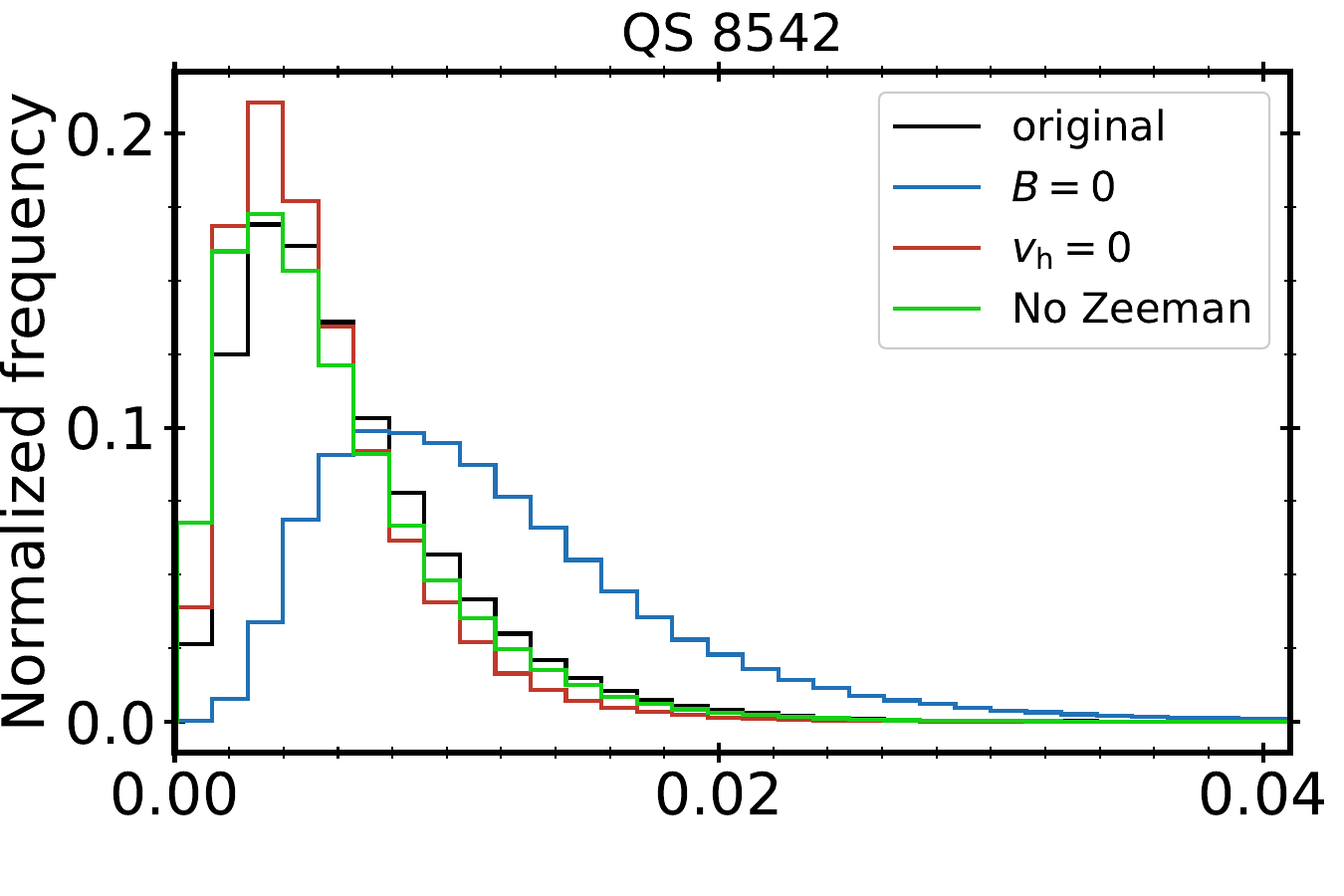}
\includegraphics[width=.49\textwidth]{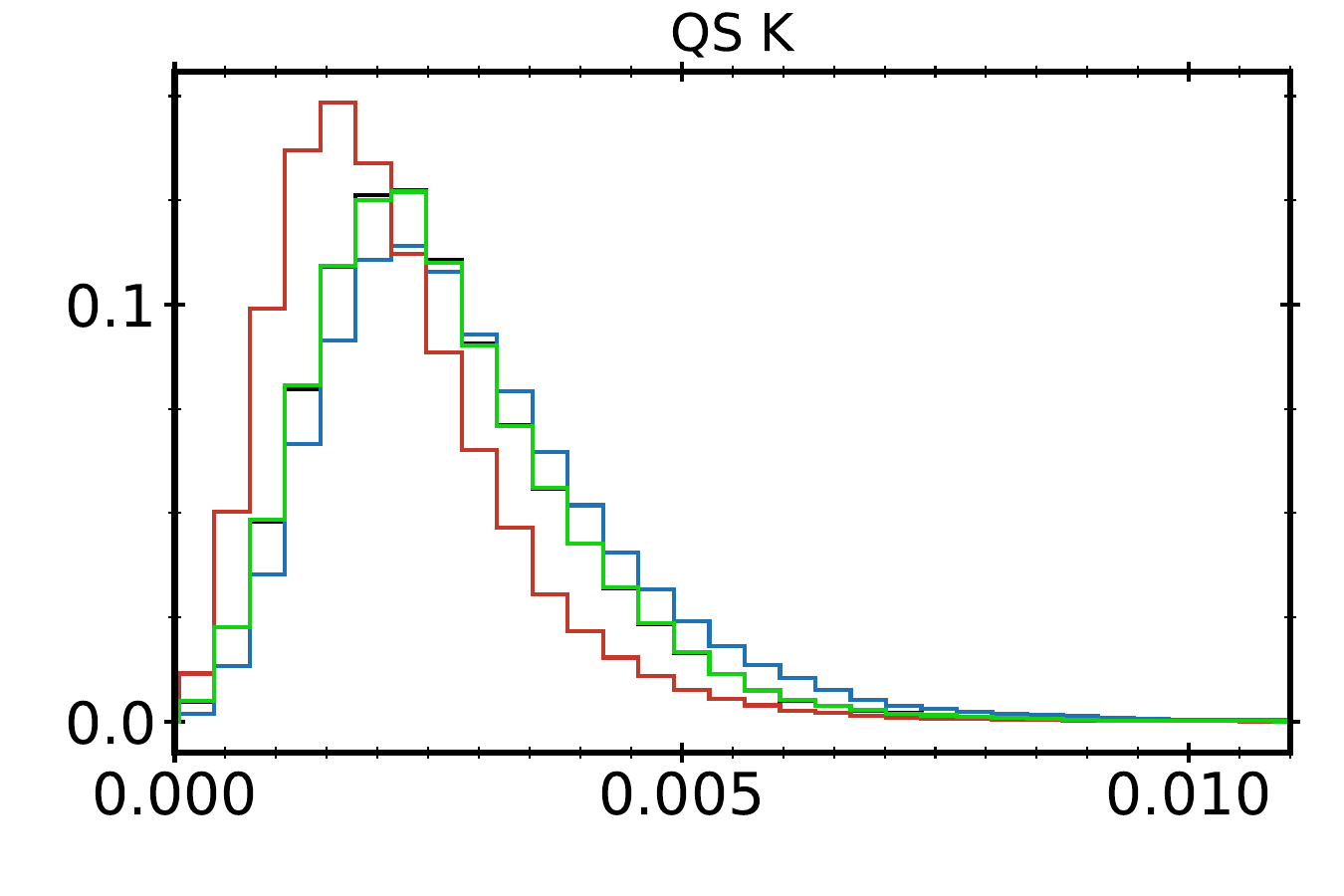}\\
\vspace{-5pt}
\includegraphics[width=.49\textwidth]{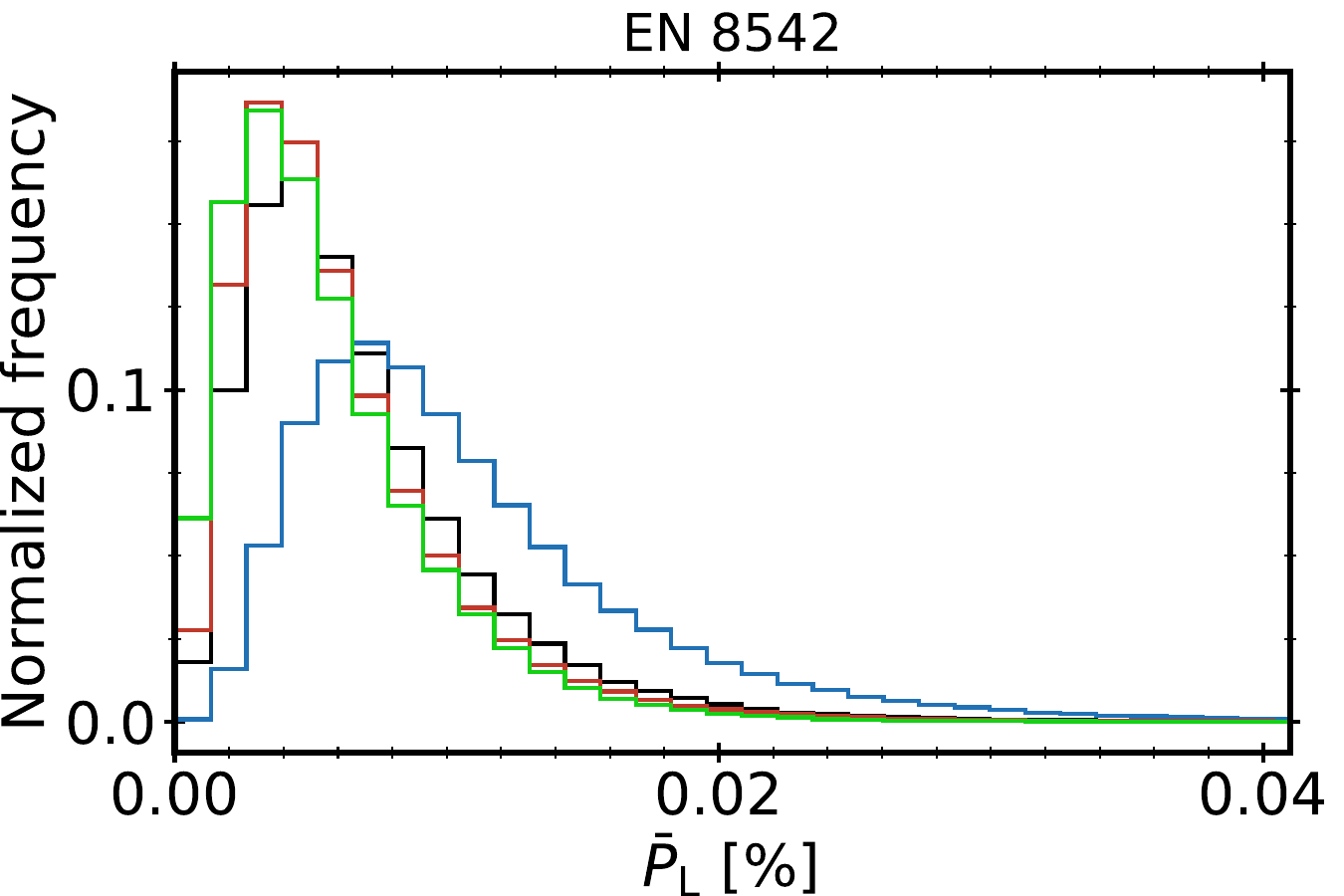}
\includegraphics[width=.49\textwidth]{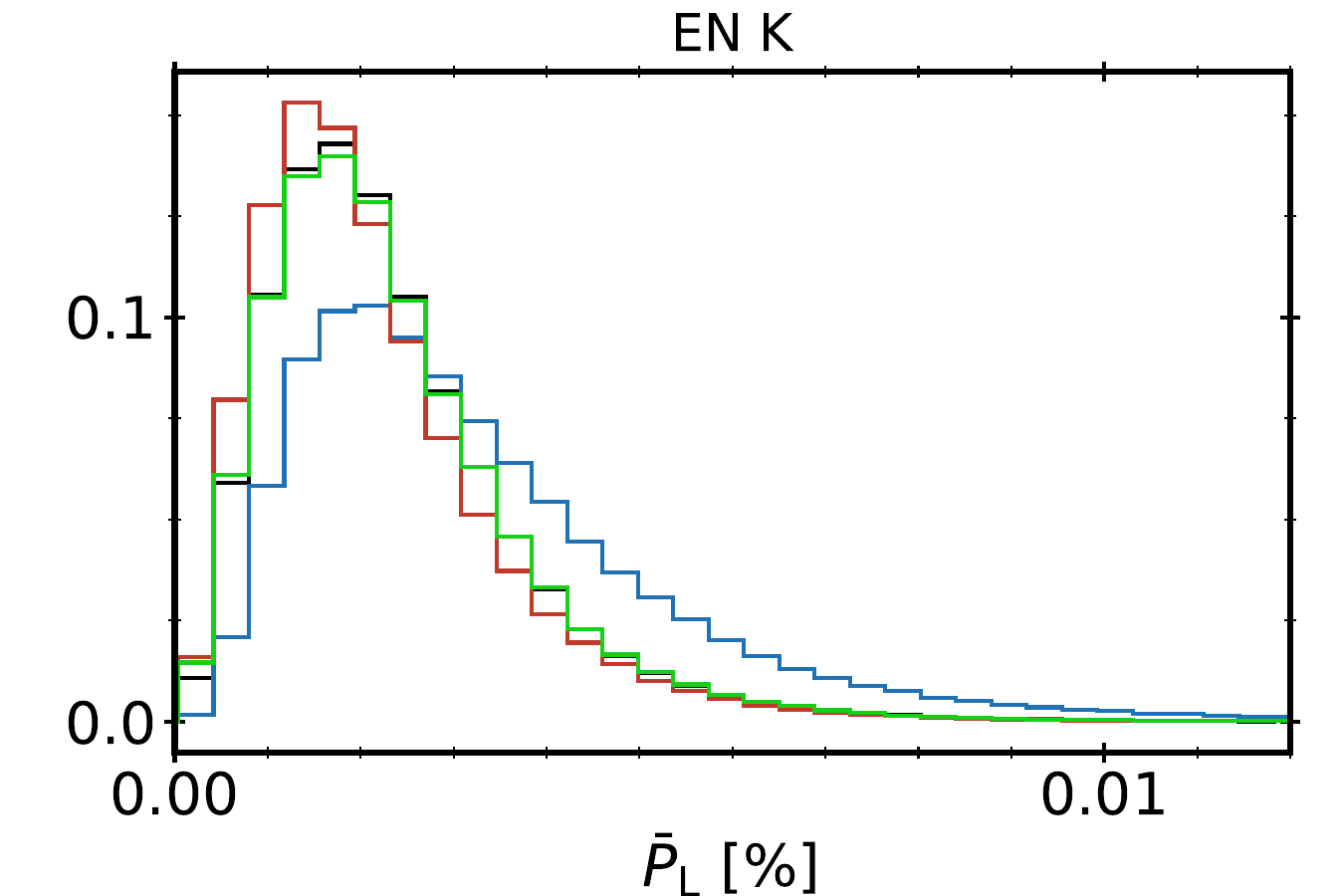}
\caption{Normalized histograms of the emergent wavelength-integrated
total linear polarization $\bar{P}_{\rm L}$ for the 8542~\AA\ (left
column) and K (right column) lines, normalized to the average continuum
intensity at $8534$~\AA\ and $3919.3$~\AA, respectively, for the QS
(top row) and EN (bottom row) models. The different colored curves
correspond to the original models (black), the calculations with the
magnetic field set to zero (blue), with the horizontal velocity
components set to zero (red), and without the Zeeman contribution to
the emergent linear polarization (green), as indicated in the legend
in the top left panel. Note that the axis ranges differ among the
panels.}
\label{F-hist_cases}
\end{figure*}

The linear polarization of the emergent spectral line radiation
results from scattering processes in anisotropically pumped atoms,
modified by the Hanle effect, together with the contribution of the
transverse Zeeman effect. Departures from isotropy in the radiation
field produce atomic polarization, while departures from axial
symmetry allow linear scattering polarization to emerge at disk center.
The vertical stratification of the atmosphere is an important source
of radiation field anisotropy, whereas horizontal thermodynamic
inhomogeneities in a three-dimensional atmosphere break its axial symmetry
\citep{MansoTrujillo1999,MansoTrujillo2011}. The Doppler shifts produced
by macroscopic velocity fields further modify the angular and frequency
distribution of the radiation illuminating the atoms
\citep[e.g.,][]{BLandiLandolfi2004,Carlinetal2012,Stepanetal2012}.
The magnetic field further modifies the linear polarization. Through
the Hanle effect, it generally alters the atomic polarization and often
depolarizes it, but it can also generate forward-scattering polarization
when it breaks a preexisting axial symmetry
\citep{Trujillo2001,Trujilloetal2002}.
In a 1D axially symmetric atmosphere, forward-scattering linear
polarization requires symmetry breaking by an inclined magnetic field
through the Hanle effect, whereas the horizontal thermodynamic inhomogeneities
and velocity fields of the present 3D models already break the axial symmetry
of the radiation field in the absence of a magnetic field.
Through the Zeeman effect, the
magnetic field can additionally produce linear polarization through the
transverse Zeeman effect. The linear polarization maps in
\frefs{F-maps_fullres} and \ref{F-maps_K_fullres} show the emergent Stokes
$Q$ and $U$ resulting from the combined action of these mechanisms.

\frefb{F-maps_cases} shows, for the EN model, the results of numerical
experiments in which different contributions to the emergent linear
polarization are selectively suppressed. We consider the
wavelength-integrated fractional total linear polarization of the
emergent spectral line radiation,
\begin{equation}
\bar{P}_{\rm L} = \frac{\int_{\lambda_0}^{\lambda_1}\sqrt{Q(\lambda)^2 +
U(\lambda)^2}\,d\lambda}{\langle I^{\rm QS}_{\rm c}\rangle
(\lambda_1 - \lambda_0)},
\end{equation}
where $\langle I^{\rm QS}_{\rm c}\rangle$ is the average continuum
intensity of the QS model at $\lambda_{\rm c}$. The values of
$\left[\lambda_0,\lambda_1,\lambda_{\rm c}\right]$ are
$\left[8543.58,8545.15,8534.00\right]$~\AA\ for the 8542~\AA\ line
and $\left[3933.64,3935.92,3919.30\right]$~\AA\ for the \ion{Ca}{2}
K line. We note that this quantity is not optimal for magnetic
field inference because the quadratic combination of Stokes $Q$ and $U$
introduces a positive noise bias \citep[e.g.,][]{Litesetal2008}.
It is, however, useful for comparing the relative changes produced by
the different numerical experiments in the noise-free synthetic profiles.

\frefb{F-hist_cases} shows the normalized histograms of $\bar{P}_{\rm L}$
for the same numerical experiments and for both the QS and EN models.
We show only the EN model in \fref{F-maps_cases}, but \fref{F-hist_cases}
shows that the main conclusions derived below also apply to the QS model.

When the magnetic field is set to zero (second column in
\fref{F-maps_cases} and blue curve in \fref{F-hist_cases}), the linear
polarization is clearly enhanced. In the histograms, the distribution
corresponding to this experiment is shifted toward larger signals for
the 8542~\AA\ line and for the K line in the EN model. For the K line
in the QS model, the shift is less pronounced, but the distribution
shows a higher frequency of large polarization signals. These zero-field
signals are entirely due to anisotropy induced scattering
polarization. Comparison with the full calculation shows that, under
the conditions of these models, the magnetic field generally reduces the
resulting linear polarization through the Hanle effect.

Setting the horizontal velocity components to zero (third column
in \fref{F-maps_cases} and red curve in \fref{F-hist_cases})
reduces the polarization signals and changes their spatial
structure in some regions (see, e.g., the region at $x\in[5,9]$
and $y\in[11,15]$ in the figure). While this effect may not be
as obvious in \fref{F-maps_cases}, the histograms in
\fref{F-hist_cases} show that suppressing the horizontal
velocities produces the largest reduction in the linear
polarization of the \ion{Ca}{2} K line among the numerical
experiments considered here.

The importance of horizontal macroscopic velocities for the emergent
linear polarization has been recognized in the literature for other
spectral lines, including the \ion{Mg}{2} k line at 2796.4~\AA\ 
\citep{delPino2015}, the \ion{Sr}{1} line at 4607~\AA\
\citep{delPinoetal2018}, and the \ion{Ca}{1} line at 4227~\AA\
\citep{Jaumeetal2021,Benedusietal2026}. While the impact of the
horizontal velocity components appears to be weaker for the 8542~\AA\
line than for the \ion{Sr}{1} 4607~\AA\ and \ion{Ca}{1} 4227~\AA\
lines, we emphasize that in our numerical experiment suppressing
the horizontal velocities, the magnetic field and its Hanle effect
remain fully included. The 8542~\AA\ line is already in the Hanle
saturation regime for magnetic field strengths of a few gauss
\citep[e.g.,][]{MansoTrujillo2010}. Its scattering polarization is
therefore significantly modified, and generally depolarized, by the
Hanle effect in this experiment, which may partly mask the impact
of the horizontal velocities. Because of the substantial
computational cost, we did not perform an additional calculation
in which both the magnetic field and the horizontal velocity
components were simultaneously suppressed.

Finally, suppressing the Zeeman contribution to the emergent
polarization (fourth column in \fref{F-maps_cases} and green curve
in \fref{F-hist_cases}) has a different impact on the two spectral
lines. For the \ion{Ca}{2} K line, the distribution of linear
polarization signals barely changes. The K line forms higher in the
atmosphere and therefore generally samples weaker magnetic fields
(see \fref{F-model-cut}). Moreover, the wavelength dependence of
the Zeeman-induced linear polarization strongly favors the longer
wavelength $8542$~\AA\ line. Consequently, the transverse Zeeman
contribution to the emergent linear polarization of the K line is
small in both the QS and EN models, and the signals are dominated
by scattering processes modified by the Hanle effect. Nevertheless,
the histograms show a small increase in the frequency of weaker
signals when the Zeeman contribution is suppressed, likely in
regions where the magnetic field is expected to be more horizontal,
such as along the magnetic loop connecting the two EN footpoints.

For the $8542$~\AA\ line, suppressing the Zeeman contribution has a
stronger impact on the distribution of linear polarization signals,
particularly in the EN model, as expected from its stronger magnetic
fields. Interestingly, suppressing the Zeeman contribution produces
the strongest reduction of $\bar{P}_{\rm L}$ among the numerical
experiments for this line in the EN model and the largest increase in
the frequency of close-to-zero signals in the QS model.

It is important to emphasize that this reduction of $\bar{P}_{\rm L}$
does not imply that the transverse Zeeman effect is the dominant
mechanism generating the linear polarization. The emergent Stokes
$Q$ and $U$ result from the combination of the scattering
polarization and Zeeman contributions, and $\bar{P}_{\rm L}$
is a nonlinear quantity constructed from $\sqrt{Q^2+U^2}$.
Consequently, the difference between the full and no-Zeeman
calculations cannot in general be interpreted as an additive
decomposition of the scattering and Zeeman contributions.
The persistence, and generally the enhancement, of the linear
polarization when the magnetic field is completely removed provides
the clearest demonstration that scattering processes alone generate
substantial disk-center linear polarization in these 3D atmospheres.

In summary, the linear polarization signals in the \ion{Ca}{2} lines
are predominantly produced by scattering processes and modified by
the magnetic field. The 8542~\AA\ line is in the Hanle saturation
regime over much of the chromosphere represented by these models.
The transverse Zeeman contribution is nonnegligible, particularly
in the regions with stronger magnetic field of the EN model, but the
widespread disk-center linear polarization remains predominantly of
scattering origin. The linear polarization of the \ion{Ca}{2} K
line is likewise dominated by scattering processes and the Hanle
effect, with only a minor transverse Zeeman contribution under the
atmospheric conditions considered here. We emphasize that the
analysis and conclusions of this section apply to the QS and
EN models considered here. In regions with stronger
transverse magnetic fields, such as sunspot penumbrae, the Zeeman
effect may make a much larger, or even dominant, contribution to the
linear polarization.


\subsection{Instrumental degradation}\label{SS-SCIP}

\begin{figure*}[htp]
\centering
\includegraphics[width=.47\textwidth]{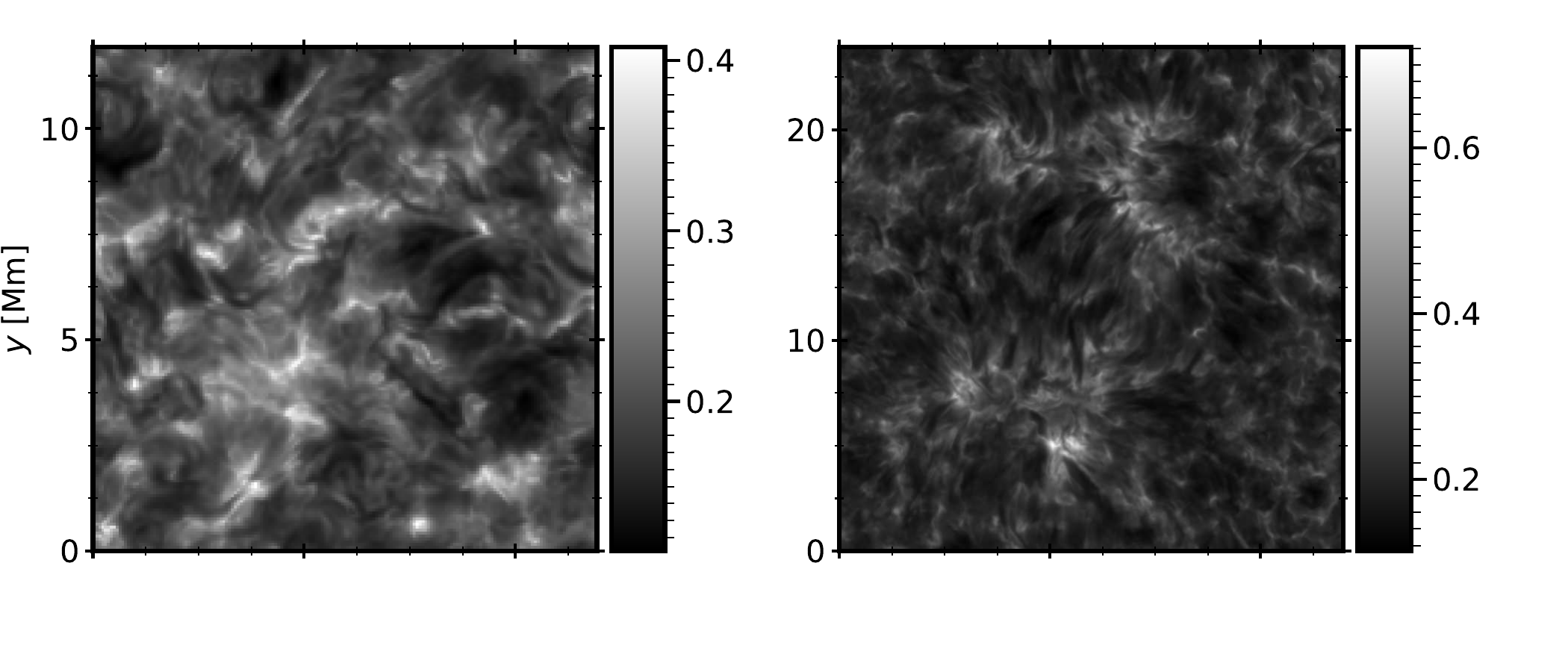}
\hspace{-16pt}
\includegraphics[width=.47\textwidth]{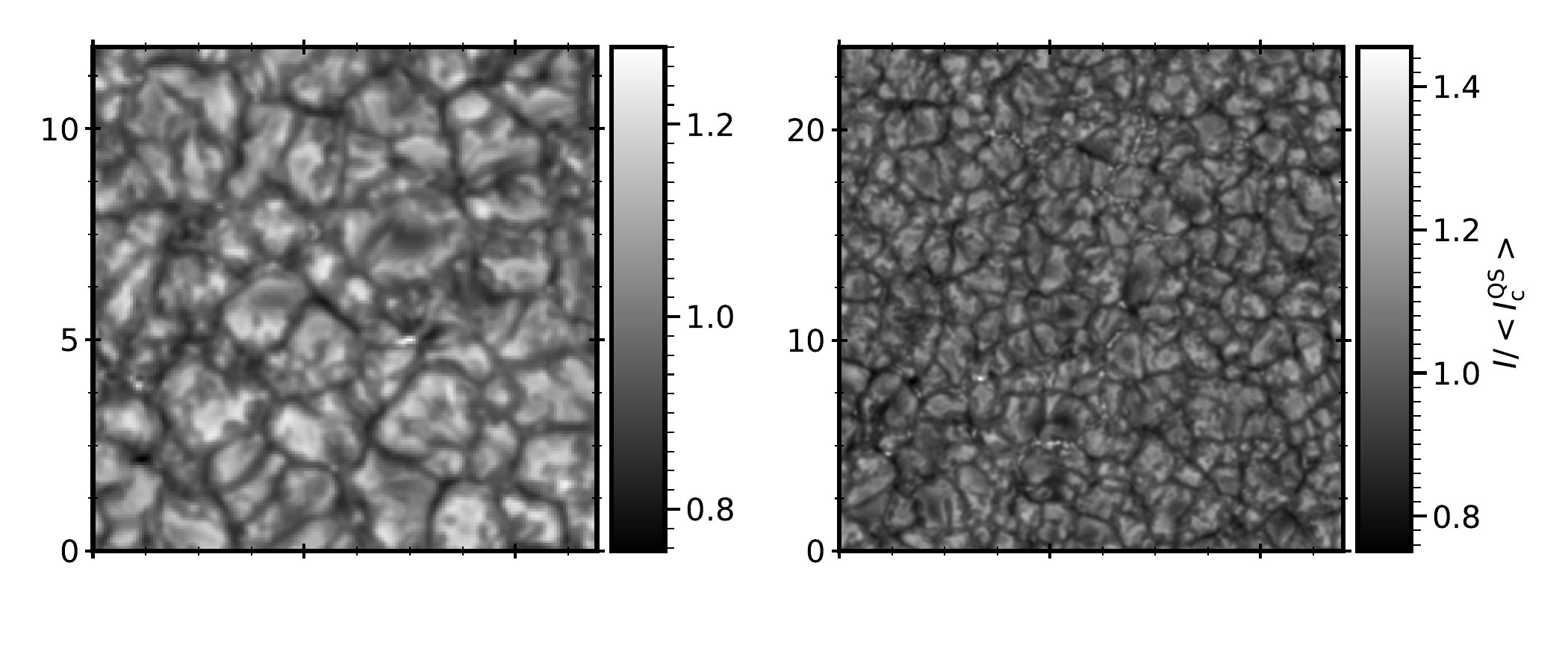}\\
\vspace{-16pt}
\includegraphics[width=.47\textwidth]{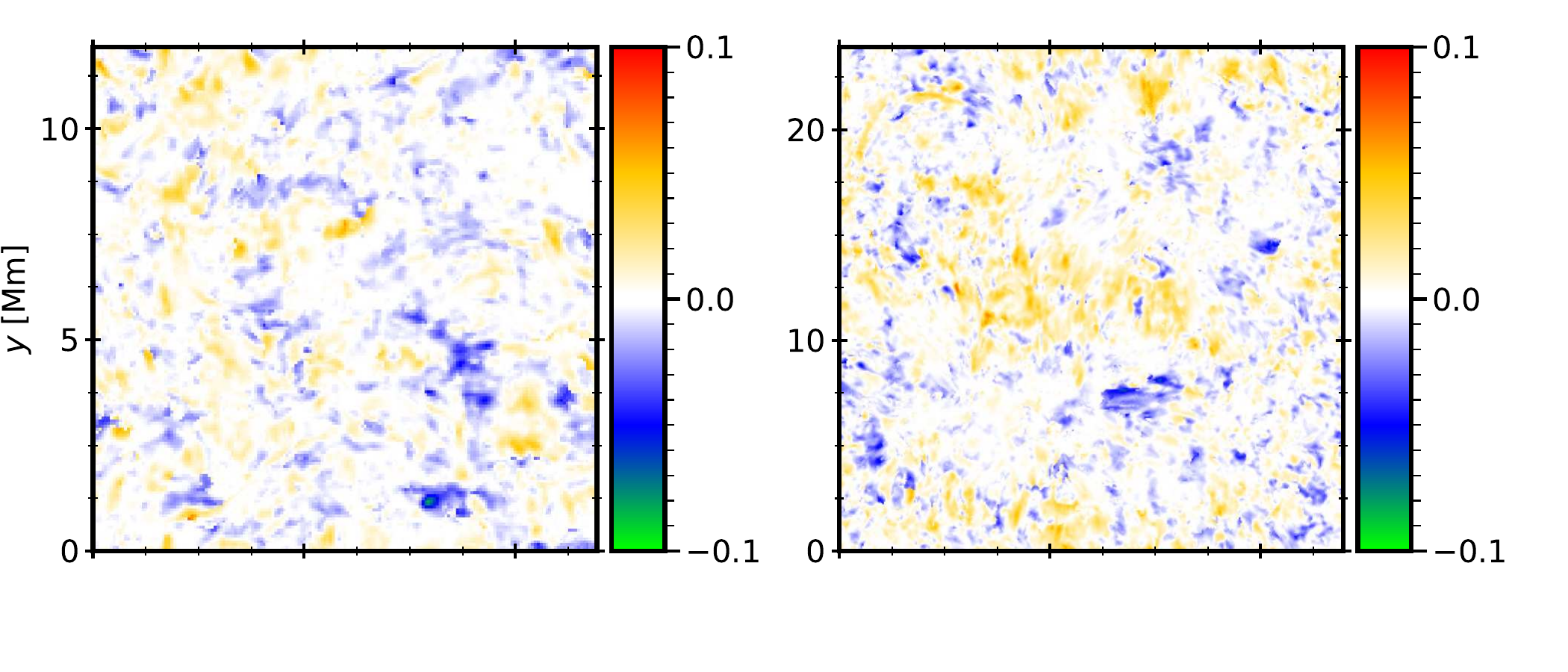}
\hspace{-16pt}
\includegraphics[width=.47\textwidth]{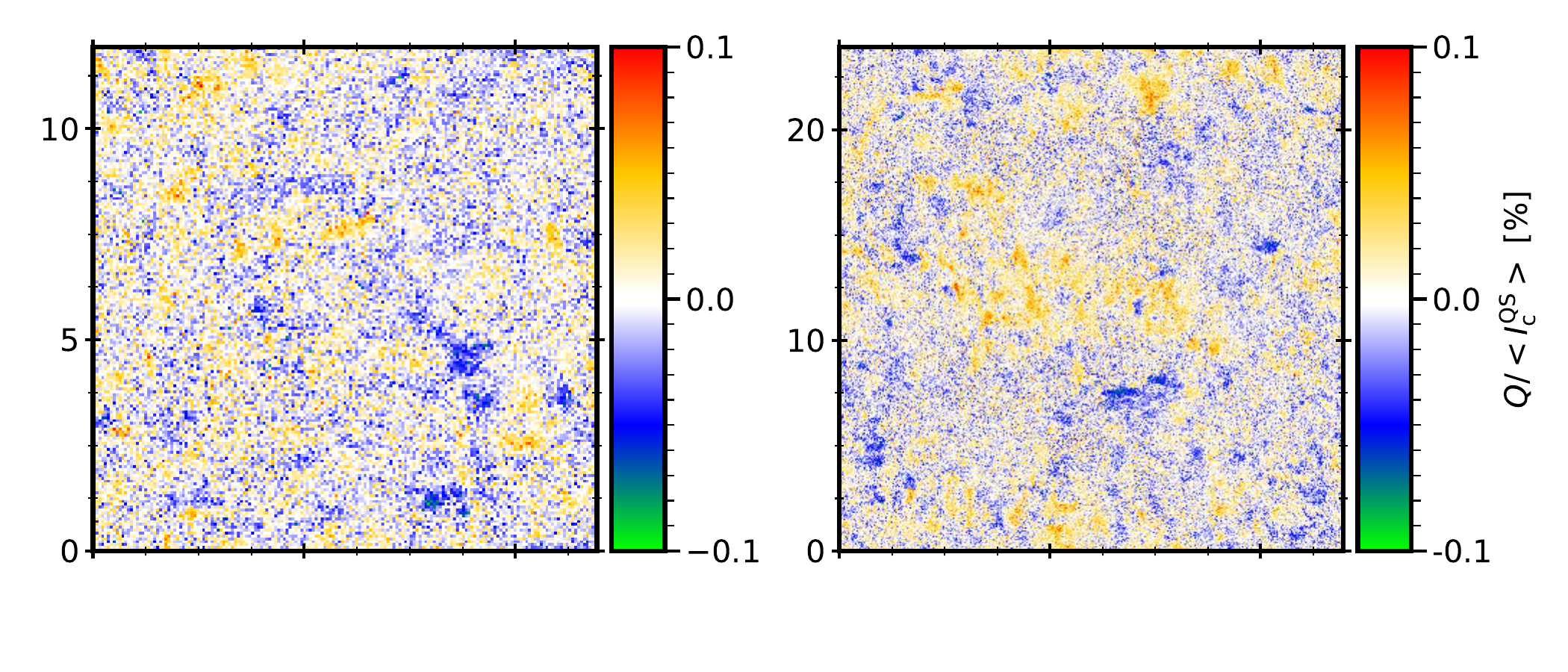}\\
\vspace{-16pt}
\includegraphics[width=.47\textwidth]{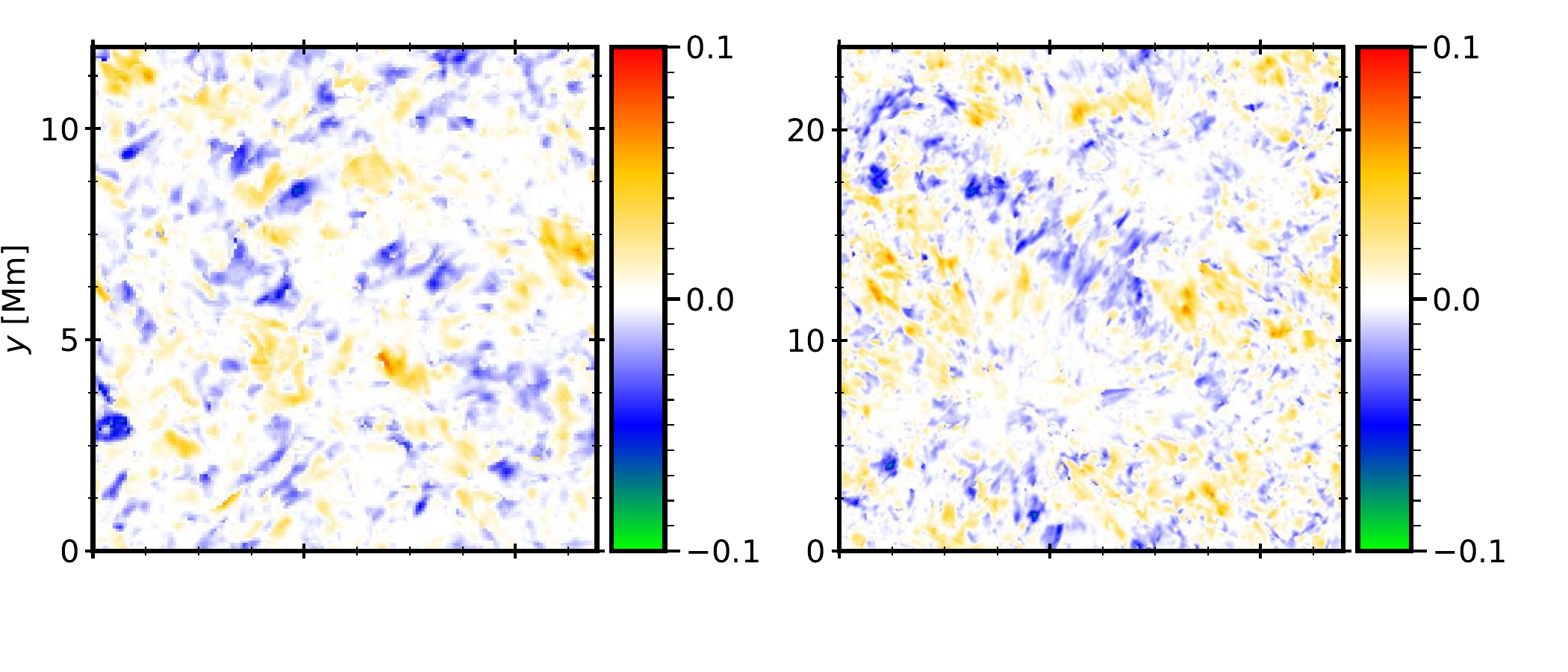}
\hspace{-16pt}
\includegraphics[width=.47\textwidth]{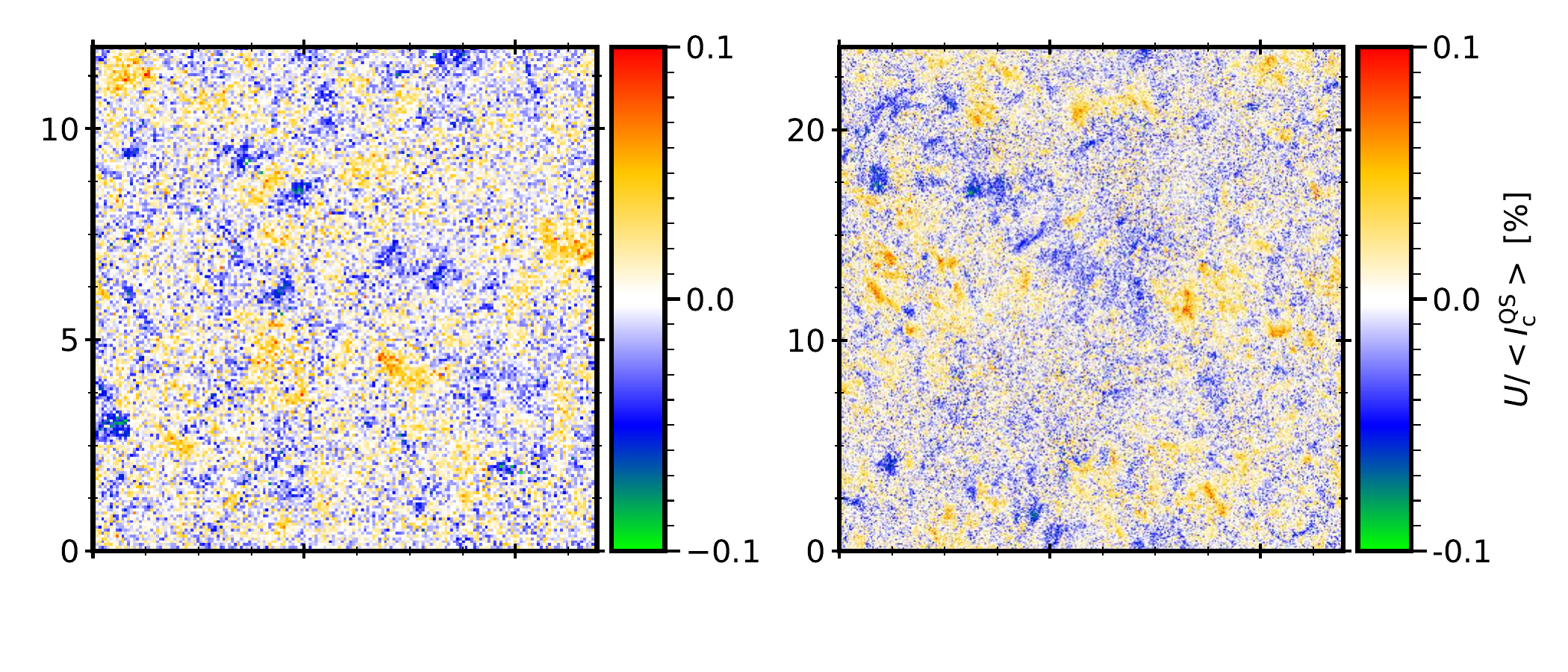}\\
\vspace{-16pt}
\includegraphics[width=.47\textwidth]{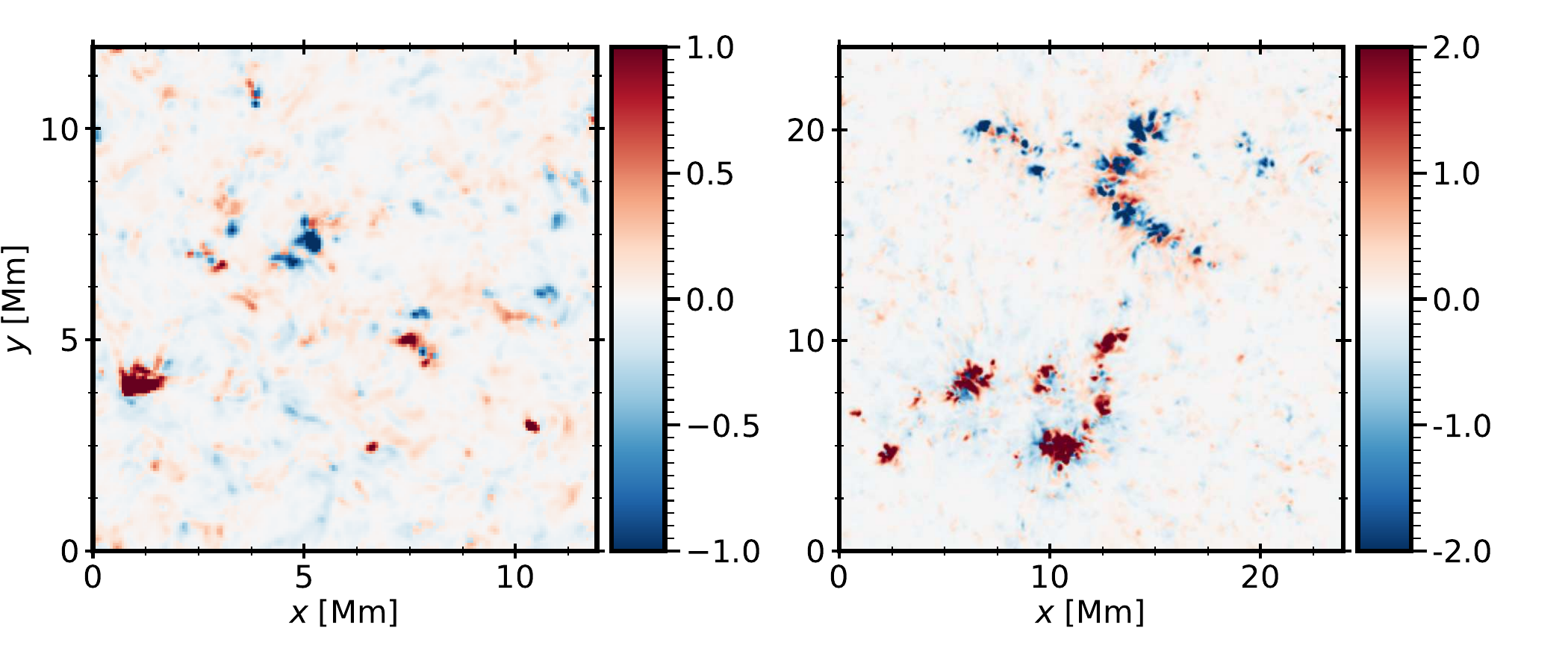}
\hspace{-16pt}
\includegraphics[width=.47\textwidth]{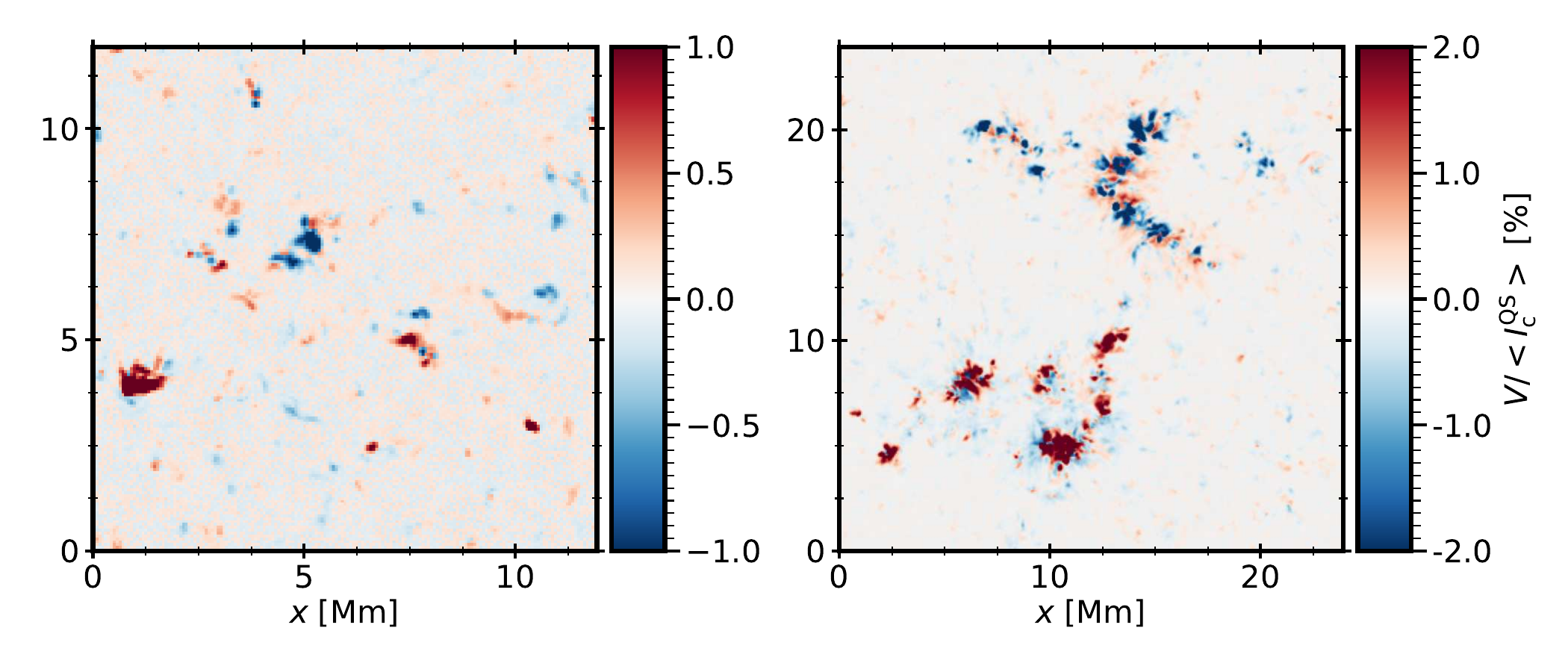}\\
\caption{Emergent Stokes $I$ (first row), $Q$ (second row), $U$
(third row), and $V$ (fourth row) at disk center for the \ion{Ca}{2}
$8542$~\AA\ line. The first and third columns show the Stokes parameters
for the QS model, while the second and fourth columns show them for the
EN model. The emergent radiation has been degraded to reproduce the
instrumental properties of the SCIP aboard Sunrise~{\sc III}. The
polarization parameters in the first and second columns are free of
noise, while Gaussian noise has been added to those in the third and
fourth columns (see Appendix~\ref{A-noise} for the details). The third
and fourth panels in the first row show the continuum intensity at
$8534$~\AA.  The intensity maps in the first and second columns of
the first row and all Stokes $Q$ and $U$ maps are shown at the
wavelength corresponding to the minimum intensity at each pixel. The
Stokes $V$ maps (fourth row) are shown at the wavelength corresponding
to the maximum absolute value of Stokes $V$ in the noise-free profiles
on the blue side of the theoretical line center. All quantities are
normalized to the average continuum intensity at $8534$~\AA\ in the
QS model. The scales of the polarization maps are the same as in
\fref{F-maps_fullres} to allow for a direct comparison.}
\label{F-maps_deg}
\end{figure*}

\begin{figure}[htp]
\centering
\includegraphics[width=.47\textwidth]{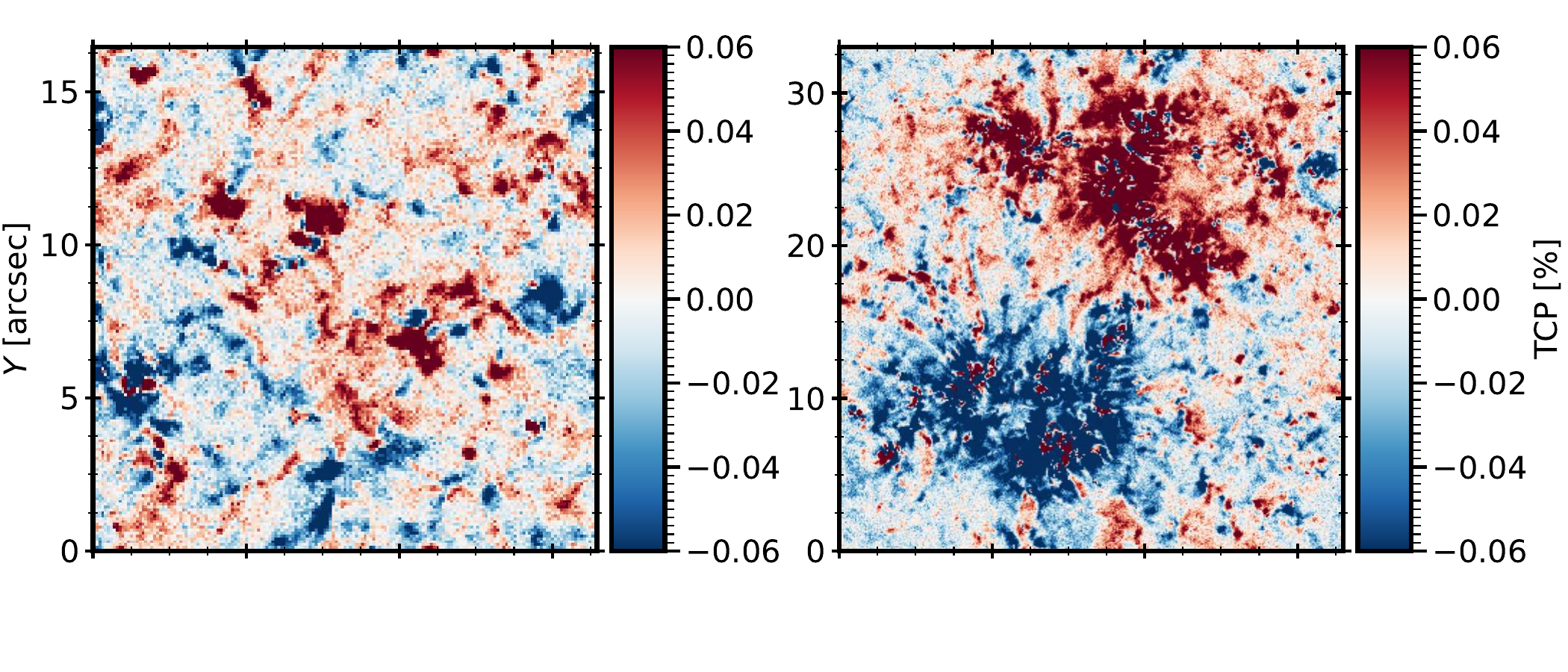}\\
\vspace{-17pt}
\includegraphics[width=.47\textwidth]{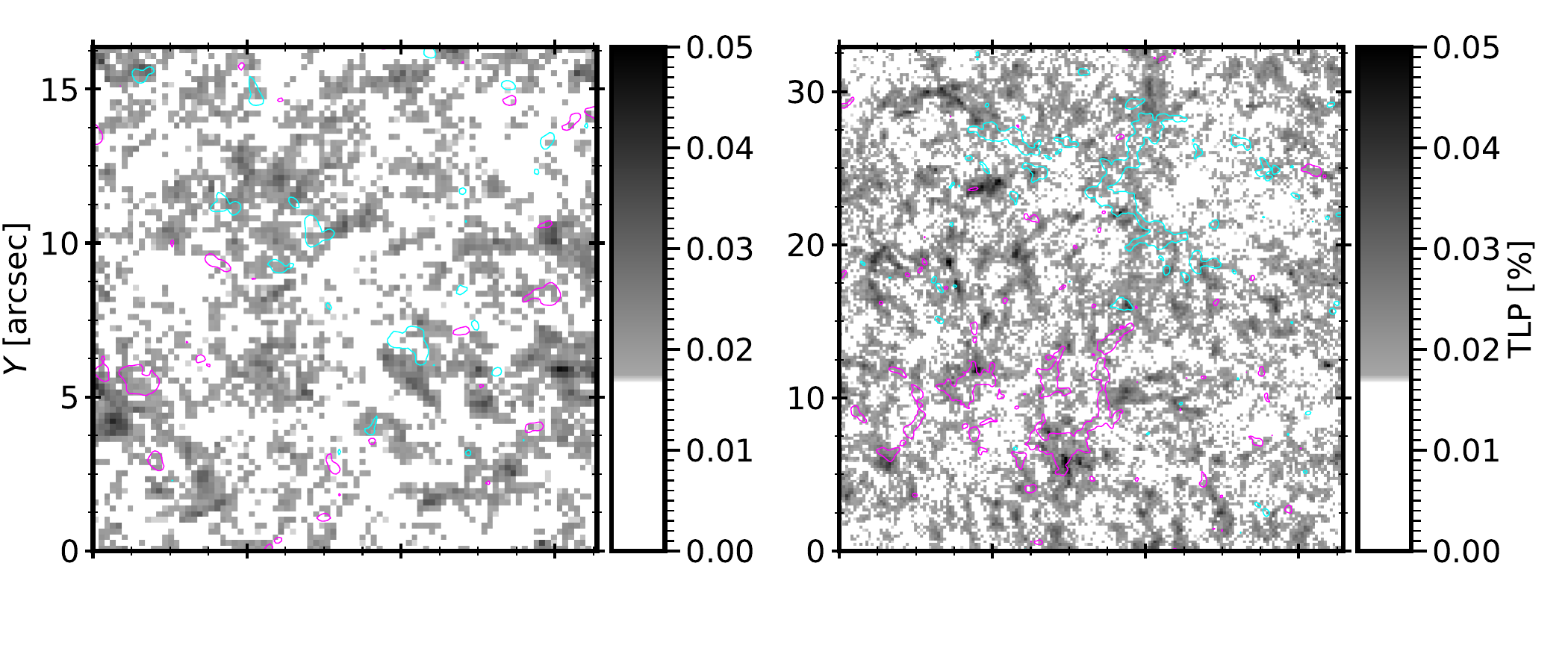}\\
\vspace{-17pt}
\includegraphics[width=.47\textwidth]{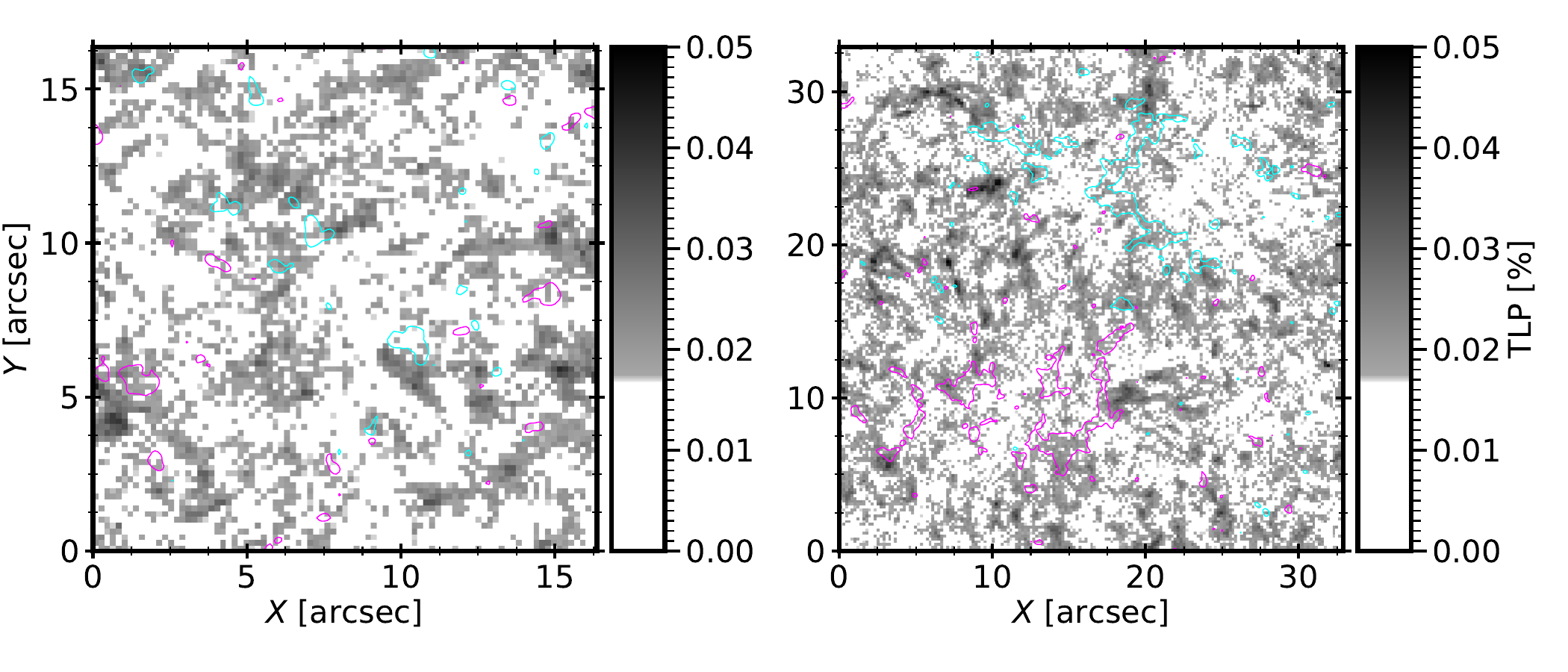}
\caption{Emergent total circular polarization (TCP; first row) and
total linear polarization (TLP; middle row) at disk center for the
\ion{Ca}{2} $8542$~\AA\ line. The third row shows the TLP obtained
after suppressing the Zeeman contribution to the emergent
polarization. The left column corresponds to the QS model, and the
right column to the EN model. The TCP and TLP have been calculated
following \cite{Kuboetal2026}, as specified in the text, from the
Stokes profiles after instrumental degradation and addition of noise
representative of SCIP. We applied $2\times2$ pixel binning to
Stokes $Q$ and $U$ before calculating the TLP to improve the signal
to noise ratio. We discarded the TLP values below $0.017$~\%
(see Appendix~\ref{A-noise}). The cyan and magenta contours indicate
the TCP values of $-1$ and $+1$~\%, respectively, for the \ion{Fe}{1}
$8468$~\AA\ line. Note that the spatial scale in this figure is in
arcseconds rather than megameters.}
\label{F-maps_TCP_TLP}
\end{figure}

\begin{figure}[htp]
\centering
\includegraphics[width=.47\textwidth]{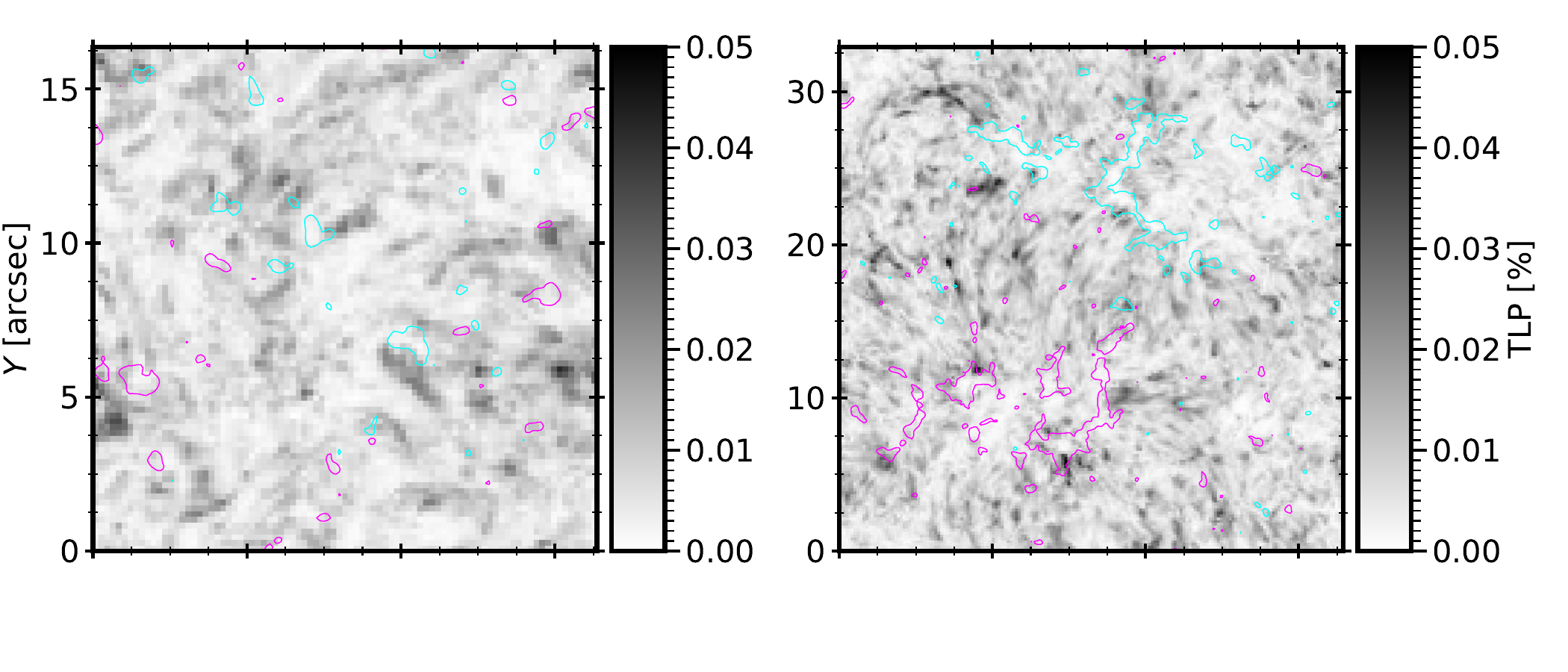}\\
\vspace{-17pt}
\includegraphics[width=.47\textwidth]{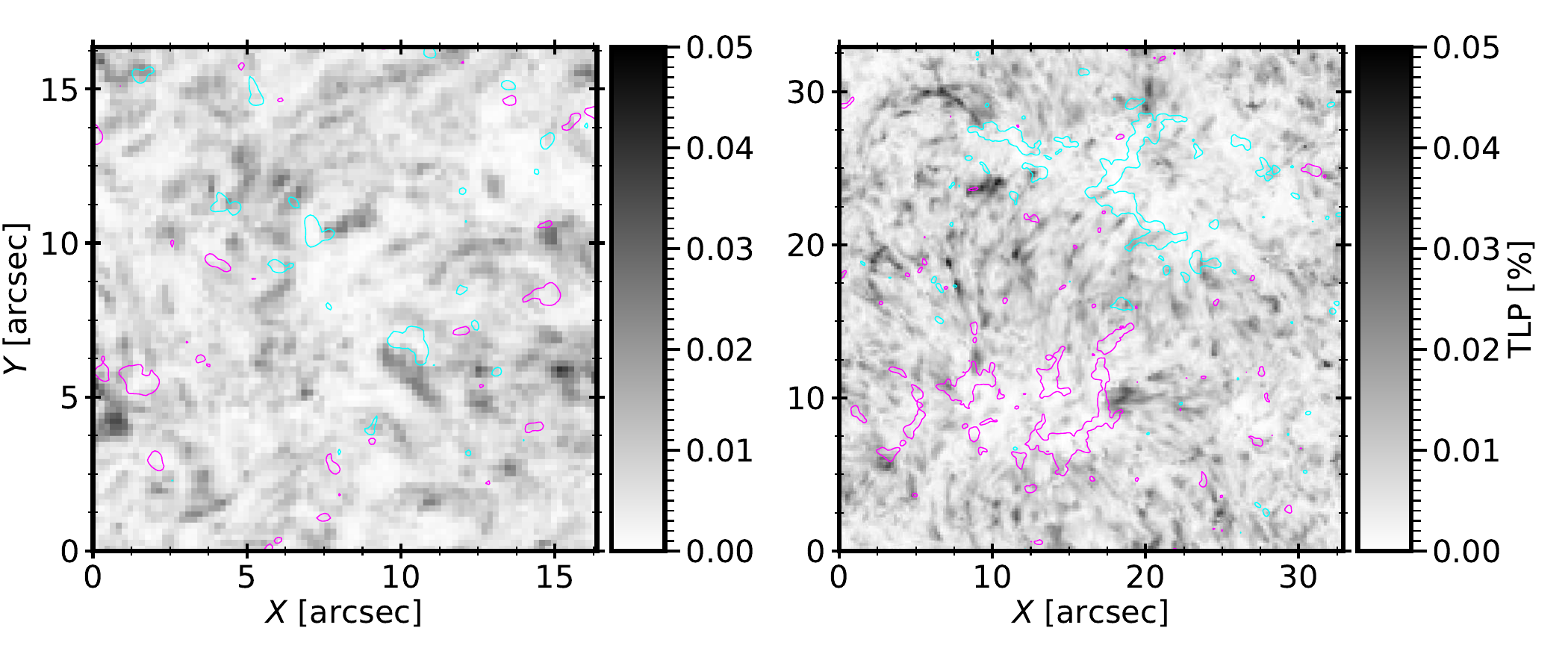}
\caption{Same as the second and third rows of \fref{F-maps_TCP_TLP},
but without photon noise.}
\label{F-maps_TLPnn}
\end{figure}

\begin{figure}[htp]
\centering
\includegraphics[width=.23\textwidth]{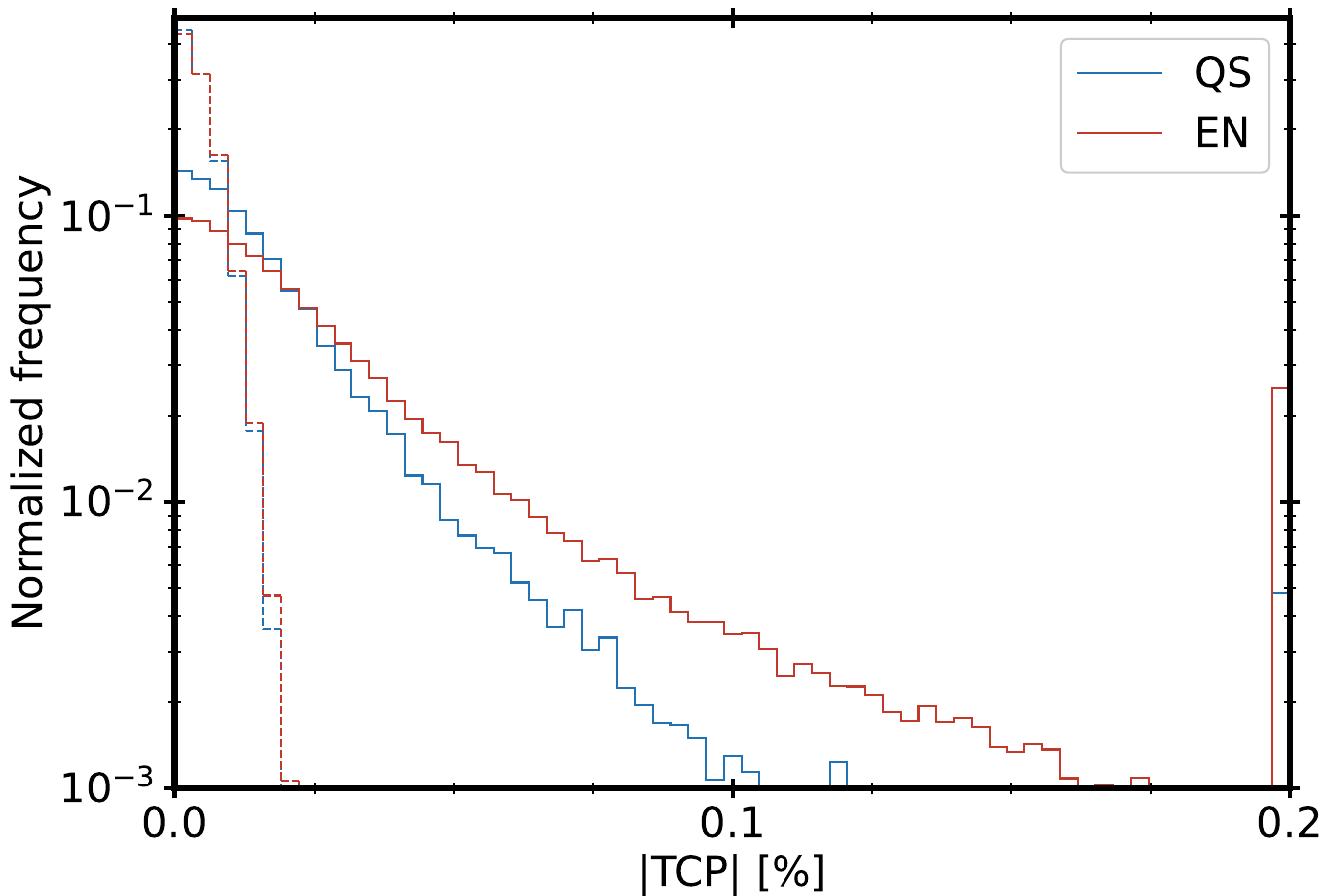}
\includegraphics[width=.23\textwidth]{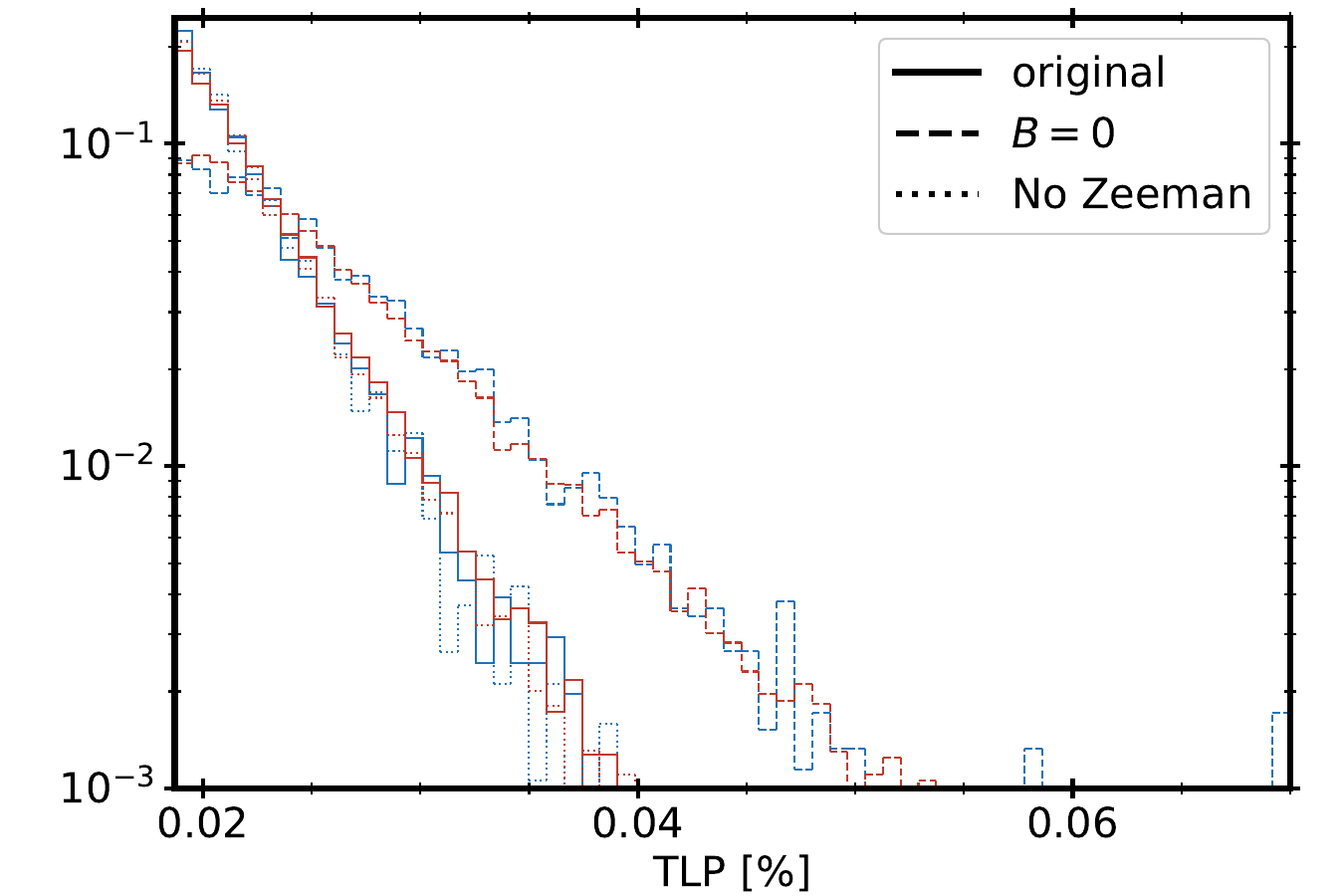}
\caption{Normalized histograms of the total circular polarization
(TCP; left panel) in absolute value and total linear
polarization (TLP; right panel) at disk center for the
\ion{Ca}{2} $8542$~\AA\ line. The blue lines correspond to the QS
model and the red lines to the EN model.
Solid lines correspond to the original QS and EN models, dashed
lines to calculations in which the magnetic field is set to zero,
and dotted lines (right panel only) to calculations in which the
Zeeman contribution to the emergent polarization is suppressed.
See the text and the caption of \fref{F-maps_TCP_TLP} for details
on the calculation of the TCP and TLP. The TLP histograms exclude
pixels below $0.0187$~\% (see Appendix~\ref{A-noise}). The last
bin in both panels includes all pixels with values larger than
the maximum value shown on the horizontal axis. Note that the
vertical axis is logarithmic in both panels.}
\label{F-hist_deg}
\end{figure}

One of the main objectives of this investigation is to predict the
polarization signals expected from state-of-the-art \gls*{mhd}
simulations of the solar atmosphere when observed with current
instrumentation. The spatial resolution of our synthetic data is
considerably higher than that of the observations, and the original
synthetic profiles are not affected by photon noise or instrumental
degradation. We therefore apply spatial and spectral degradation
and add photon noise to the synthetic profiles to approximate the
observing conditions of SCIP. 

We apply the following procedure: (i) convolution with the Airy
point spread function corresponding to a $1$-m telescope;
(ii) convolution with a square kernel of $0.\!\!^{\prime\prime}094$
and resampling to the same spatial step, corresponding to the
plate scale and projected slit width; (iii) convolution in
wavelength with a Gaussian kernel with a \gls*{fwhm} of $37$~m\AA;
(iv) resampling to a wavelength grid with a step of $39.5$~m\AA;
and optionally, (v) addition of Gaussian noise with
$\sigma=4\cdot10^{-4}$ in the continuum to Stokes $Q$, $U$,
and $V$ (see Appendix~\ref{A-noise} for details).

The adopted instrumental degradation follows the specifications of
SCIP \citep{Katsukawaetal2020,Katsukawaetal2026} aboard
Sunrise~{\sc III} \citep{KorpiLaggetal2025,Solankietal2026}.
The instrumental parameters are taken from these references,
except for the spectral sampling and noise level, which are taken
from \cite{Kuboetal2026}, and the spectral point spread function,
which was experimentally determined by the SCIP team and is well
represented by a Gaussian with the \gls*{fwhm} given above. SCIP
observed both the 8498 and 8542~\AA\ lines of \ion{Ca}{2}; hereafter,
we focus on the 8542~\AA\ line.

After instrumental degradation, the intensity contrast is reduced, as
expected (compare the first row of \fref{F-maps_deg} with
\fref{F-maps_fullres}), although the main spatial structures remain
visible. The maximum polarization amplitudes are likewise reduced
because spatial and spectral degradation cause cancellation between
signals of opposite sign. In circular polarization (bottom row of
\fref{F-maps_deg}), the magnetic concentrations and their polarities
become clearer after degradation. Nevertheless, the Stokes $V$
profiles are not necessarily simple antisymmetric profiles, nor are
the intensity profiles necessarily standard atlas-like absorption
profiles. As discussed in Section~\ref{SS-emergent}, this spectral
complexity can produce an apparent mixing of polarities when the maps
are constructed from the sign of Stokes $V$ at the wavelength of its
maximum absolute amplitude. Importantly, the degraded calculations
predict Stokes $Q$ and $U$ signals that remain detectable above the
adopted noise level (second and third rows of the third and fourth
columns in \fref{F-maps_deg}).

For comparison with the SCIP observations reported by
\cite{Kuboetal2026}, we adopt their definitions of total circular
polarization (TCP) and total linear polarization (TLP). We reproduce
them here for convenience:
\begin{subequations}\label{EQ-TCLP}\begin{align}
& TCP = \frac{\sum_i \omega_i \frac{V(\lambda_0 + \Delta\lambda_i)}{I_{\rm c}}}{\sum_i|\omega_i|} ,  \\
TLP = &\frac{\sum_i\sqrt{\left(\frac{Q(\lambda_0+\Delta_i)}{I_{\rm c}}\right)^2 +
                         \left(\frac{U(\lambda_0+\Delta_i)}{I_{\rm c}}\right)^2}}{N},
\end{align}\end{subequations}
where $\lambda_0$ is the wavelength of minimum intensity at each pixel,
$\Delta\lambda_i$ is the wavelength offset of the $i$-th spectral
sample from $\lambda_0$, and $I_{\rm c}$ is the continuum intensity,
taken here at $8534$~\AA. The weight $\omega_i$ is $+1$ for
$\Delta\lambda_i\in[-\lambda_1,-\lambda_{\rm c}]$, $-1$ for
$\Delta\lambda_i\in[\lambda_{\rm c},\lambda_1]$, and $0$ otherwise.
For the TLP, $N$ is the number of spectral samples within
$\Delta\lambda_i\in[-\lambda_1,\lambda_1]$. We adopt
$\lambda_{\rm c}=39.5$~m\AA\ and $\lambda_1=356$~m\AA.

As in \cite{Kuboetal2026}, we apply $2\times2$ pixel binning to the
Stokes $Q$ and $U$ maps before calculating the TLP to improve the
signal to noise ratio. Because the TLP is a positive-definite quantity
constructed from the quadratic combination of Stokes $Q$ and $U$,
photon noise introduces a positive bias. We therefore apply a
threshold below which the TLP values are discarded. Different
thresholds are used for the maps and histograms; their values and
justification are described in Appendix~\ref{A-noise}.

The top row of \fref{F-maps_TCP_TLP} shows the resulting TCP. In
the EN model (top right panel), the two strong magnetic
concentrations are clearly visible. Their morphology should not
be compared directly with the network patches observed by
\cite{Kuboetal2026}, because the EN simulation contains two well
defined opposite polarity concentrations connected by a
relatively organized loop-like magnetic field. The amplitudes
also depend on the particular magnetic field strengths
represented by the model. In the QS model (top left panel),
the TCP shows spatial patterns qualitatively similar to those
seen in the internetwork regions of \cite{Kuboetal2026}. The
particular sizes and amplitudes of individual patches depend on
the specific realization of the atmosphere. A statistical
comparison of the TCP distributions is therefore more meaningful
than a direct comparison of individual spatial structures.

The middle row of \fref{F-maps_TCP_TLP} shows the TLP, while the top
row of \fref{F-maps_TLPnn} shows the corresponding maps without
photon noise and without applying a threshold. Many of the
signals that remain after adding noise and applying the threshold
occur at locations where intrinsic TLP is present in the noise-free
maps. However, some apparently significant TLP features are produced
or substantially enhanced by noise. For example, inside the magenta
contour around $(15,7)$~arcsec in the EN model, an apparent TLP
signal in \fref{F-maps_TCP_TLP} has no clear counterpart in the
noise-free map. This feature disappears if a threshold encompassing
essentially the entire noise distribution is adopted (e.g.,
$0.024$~\%; see Appendix~\ref{A-noise}). Such a conservative
threshold, however, would also remove many genuine weaker signals.

The comparison between \frefs{F-maps_TCP_TLP} and \ref{F-maps_TLPnn}
also shows that photon noise systematically increases the measured
TLP because of the already mentioned bias. Consequently,
the amplitudes and detailed morphology of individual TLP features
cannot be interpreted without accounting for this noise bias.

Despite this quantitative limitation, the degraded synthetic
profiles demonstrate that intrinsic disk-center linear polarization
of the magnitude predicted by the models can remain detectable under
SCIP-like observing conditions. The bottom rows of
\frefs{F-maps_TCP_TLP} and \ref{F-maps_TLPnn} show the TLP obtained
when the Zeeman contribution to the emergent polarization is
suppressed. Together with the numerical experiments discussed
in Section~\ref{SS-cases}, these maps provide strong evidence that the
widespread disk-center linear polarization detected by SCIP in
\ion{Ca}{2} 8542~\AA\ is predominantly produced by scattering of
anisotropic radiation, particularly in internetwork regions.

Finally, \fref{F-hist_deg} shows the TCP and TLP distributions for
the QS and EN models, including the original calculations and the
experiments in which the magnetic field is set to zero. In the
absence of a magnetic field, there is no physical circular
polarization, so the resulting TCP distribution is entirely produced
by the added Gaussian noise, with
$\sigma(\lambda)=0.0004\cdot\sqrt{I_{\rm c}}\sqrt{I(\lambda)}$
(see Appendix~\ref{A-noise}). The noise-only TCP distributions are
therefore essentially the same for both models. The original
calculations show TCP signals clearly above the noise, with larger
amplitudes in the EN model, as expected from its stronger magnetic
fields. A direct comparison of these distributions with those
derived from the SCIP observations would provide a useful statistical
test of the magnetic properties represented by the models.

The TLP distributions show the opposite response to removing the
magnetic field. When the field is set to zero, the intrinsic
scattering polarization persists and generally increases because the
Hanle depolarization is removed, as discussed in
Section~\ref{SS-cases}. This contrasting behavior of the TCP and
TLP provides a particularly clear distinction between the
Zeeman dominated circular polarization and the linear polarization
predominantly generated via scattering. Because the 8542~\AA\
line is in the Hanle saturation regime for magnetic fields of
only a few gauss, the TLP distributions can be similar in the QS and
EN models despite their different distributions of magnetic field
strength. In the saturation regime, the scattering polarization
retains sensitivity mainly to the magnetic field orientation
rather than to its strength.


\section{Summary and Conclusions}\label{S-conclusions}

We have investigated the disk-center polarization of the \ion{Ca}{2} resonance
doublet and \gls*{ir} triplet by solving the 3D non-LTE problem of polarized
\gls*{rt}, under the \gls*{crd} approximation, in two MURaM-ChE \gls*{mhd}
models representative of quiet Sun (QS) and enhanced network (EN) conditions.
Using PORTA, we have accounted for atomic level polarization and the joint
action of the Hanle and Zeeman effects and calculated the emergent Stokes $I$,
$Q$, $U$, and $V$ profiles. Numerical experiments in which we selectively
suppress the magnetic field, the horizontal components of the macroscopic
velocity, or the Zeeman contribution have allowed us to identify the physical
mechanisms responsible for the predicted polarization signals.

The spatially averaged disk-center intensity profiles show good agreement
with the atlas for the 8498~\AA\ line in the QS model, whereas the synthetic
8542 and 8662~\AA\ profiles do not fully reproduce the observed line depths.
For the \ion{Ca}{2} H and K lines, a detailed comparison outside the line
core is not expected because our calculations neither include the numerous
spectral blends in the wings nor account for \gls*{prd}.

Our calculations show that significant linear polarization is naturally
produced at disk center in the \ion{Ca}{2} lines of both the QS and EN
models, except for the \ion{Ca}{2} H line (see Section~\ref{SS-emergent}).
The existence of this linear polarization does not require the transverse
Zeeman effect \citep{StepanTrujillo2016}.

The magnetic field substantially modifies these signals through the Hanle
effect. When the magnetic field is suppressed, the calculated linear
polarization generally increases, revealing the significant Hanle
depolarization present in the full calculations. For the \ion{Ca}{2}
\gls*{ir} 8542 and 8662~\AA\ lines, the Hanle effect
is already saturated for field
strengths of only a few gauss, so that over much of the modeled
chromosphere its influence on the linear polarization depends mainly on
the magnetic field orientation rather than on its strength. This helps
explain why some statistical properties of the linear polarization are
similar in the QS and EN models despite their different distributions of
magnetic field strength.

Macroscopic velocities constitute another important source of symmetry
breaking. Suppressing their horizontal components generally reduces the
linear polarization and changes its spatial distribution. The Doppler
shifts associated with the 3D velocity field modify the angular and
frequency distribution of the radiation pumping the atoms and thereby
contribute to the generation of atomic polarization. Horizontal
velocities, together with horizontal thermodynamic inhomogeneities,
must therefore be included in realistic calculations of disk-center
scattering polarization.

The relative importance of the transverse Zeeman effect depends strongly
on the spectral line and magnetic environment. For the \ion{Ca}{2} K
line, suppressing the Zeeman contribution produces only minor changes
in the linear polarization, demonstrating that the signal is dominated
by scattering processes modified by the Hanle effect under the
atmospheric conditions considered here. For \ion{Ca}{2} 8542~\AA, the
transverse Zeeman contribution is more significant, particularly in the
stronger field EN model. Nevertheless, our numerical experiments show
that scattering of anisotropic radiation remains the predominant
physical origin of the widespread disk-center linear polarization of
this line. In contrast, the circular polarization is dominated by the
longitudinal Zeeman effect and therefore traces the magnetic field
distribution in a fundamentally different way.

A central objective of this work has been to compare these theoretical
predictions with the recent SCIP/Sunrise~{\sc III} observations of
\ion{Ca}{2} 8542~\AA\ reported by \cite{Kuboetal2026}. We therefore
subjected the synthetic Stokes profiles to spatial and spectral
degradation representative of SCIP and added photon noise consistent
with its polarimetric sensitivity. The degraded calculations show that
intrinsic Stokes $Q$ and $U$ signals of the amplitudes predicted by
the models can remain detectable at the SCIP noise level. Our
degradation does not, however, account for the temporal evolution of
the solar atmosphere over the time interval spanned by the
acquisition of the accumulated frames and raster scan. Such
temporal evolution may produce additional cancellation of the
polarization signals, so the detectability inferred from our degraded
snapshots should be regarded as an upper estimate.

We constructed the same total circular polarization (TCP) and total
linear polarization (TLP) observables used in the observations. The
synthetic circular polarization remains clearly detectable after
instrumental degradation, with stronger signals in the EN model and
spatial patterns associated with the simulated magnetic concentrations.
The synthetic Stokes $Q$ and $U$ signals also remain detectable, and
the resulting TLP maps display spatially extended linear polarization
in both models, including internetwork regions away from the stronger
magnetic concentrations traced by circular polarization.

The simultaneous behavior of the TCP and TLP is particularly informative.
Whereas the physical circular polarization signal vanishes when the
magnetic field is removed, leaving only the noise contribution to the TCP,
the linear polarization persists and generally becomes stronger because
the Hanle depolarization is removed. The contrasting response of the two
observables demonstrates that the widespread disk-center TLP cannot be
interpreted simply as a proxy for the transverse magnetic field
because it is predominantly produced by the scattering of anisotropic
radiation. The magnetic field modifies this polarization through the
Hanle effect, while the transverse Zeeman effect provides an additional
contribution that becomes increasingly important in regions with stronger
field.

An important distinction must nevertheless be made between the physical
origin of the underlying linear polarization and the quantitative
interpretation of the TLP observable. Since TLP involves a quadratic
combination of Stokes $Q$ and $U$, photon noise introduces a positive
bias that is not removed by averaging over wavelength. Our forward
modeling shows that this bias can enhance the inferred TLP and can
generate apparently significant signals at individual spatial locations.
Some apparently significant TLP features can therefore be produced or
substantially enhanced by noise, whereas many genuine weaker signals
would be rejected if a threshold encompassing essentially the entire
noise distribution were adopted. Consequently, the detailed morphology
and amplitudes of the TLP maps, and particularly their statistical
comparison with synthetic data, require careful consideration of the
noise properties and the adopted detection threshold. In addition, the
continuum noise estimate used here may not represent exactly the
effective noise around the \ion{Ca}{2} 8542~\AA\ line core. These
limitations affect the quantitative interpretation of the TLP
observable, but do not alter our main conclusion concerning the physical
origin of the underlying linear polarization detected by SCIP.

Our conclusions apply to the quiet Sun and moderately magnetized enhanced
network conditions represented by the atmospheric models considered here.
In more strongly magnetized structures, such as strong network
concentrations or sunspot penumbrae, the transverse Zeeman effect may
make a much larger, or even dominant, contribution to the linear
polarization. Within the regime studied here, however, disk-center linear
polarization in \ion{Ca}{2} 8542~\AA\ cannot in general be interpreted as
a transverse Zeeman diagnostic alone.

Recent advances in 3D \gls*{mhd} modeling of the quiet solar chromosphere
open new opportunities for investigating its physical conditions and
magnetic fields. In the quiet solar photosphere, the combination of
scattering polarization observations with 3D \gls*{rt} modeling made it
possible to diagnose unresolved small-scale magnetic fields through the
Hanle effect \citep{Trujilloetal2004}. Subsequent calculations using more
advanced 3D magnetoconvection models showed that their magnetic field
strength and structure can be tested directly against the observed
scattering polarization \citep{delPinoetal2018}. The new generation of
MURaM-ChE models may now offer a similar opportunity for the quiet solar
chromosphere. Together with high sensitivity spectropolarimetric
observations and full 3D non-LTE polarized radiative transfer, they
may enable quantitative tests of the unresolved small-scale chromospheric
magnetic field through the scattering polarization and Hanle effect of
chromospheric lines.

Spectropolarimetric observations of chromospheric lines with high spatial
resolution and polarimetric sensitivity provide a particularly promising
means of pursuing this goal. The SCIP observations reported by
\cite{Kuboetal2026} illustrate the diagnostic potential of such
measurements. A natural next step is to extend the present analysis beyond
disk center by investigating the center-to-limb variation of the
\ion{Ca}{2} polarization for the different lines of sight considered here.
Of particular interest is the comparison of the predicted CLV of the
\ion{Ca}{2} 8542~\AA\ linear polarization with the spectropolarimetric
observations across the solar disk reported by \cite{Harvey2020}. The
joint analysis of linear and circular polarization is especially valuable:
the circular polarization produced by the Zeeman effect provides
constraints on the magnetic field, while the linear polarization reflects
the combined influence of 3D symmetry breaking, atomic level polarization,
and the Hanle and transverse Zeeman effects.

\acknowledgements

We thank Dr.~D.~Przybylski for kindly providing the rMHD models considered
in this work.
T.P.A.'s participation in the publication is part of the Project 
RYC2021-034006-I, funded by MICIN/AEI/10.13039/501100011033, and the European 
Union “NextGenerationEU”/RTRP. 
The authors acknowledge support from the Agencia Estatal
de Investigación del Ministerio de Ciencia, Innovación y Universidades (MCIU/AEI)
under grant ``Polarimetric Inference of Magnetic Fields'' and the European
Regional Development Fund (ERDF) with reference
PID2022-136563NB-I00/10.13039/501100011033.
The Instituto de Astrof\'isica de Canarias has been accredited as Centro
de Excelencia Severo Ochoa, a distinction awarded by the Spanish
State Research Agency for the period 2026-2031.
The authors also acknowledge the computational resources provided
by the Barcelona Supercomputing Center (BSC) through the Spanish
Supercomputing Network (RES) on the MareNostrum supercomputer,
under allocation RES-BCV-2024-0-0000. 

\software{numpy \citep{numpy}, Matplotlib \citep{matplotlib}}

\clearpage
\appendix


\section{Memory requirements}
\label{A-memory}

The solution of the 3D non-LTE polarized \gls*{rt} problem with PORTA has
substantial memory requirements. At each spatial grid point, the quantities
that must be stored include the thermodynamic and atomic properties of the
atmosphere: the temperature, the atomic number density, the macroscopic velocity
and magnetic field vectors, the microturbulent velocity, the damping parameter
for each permitted transition, the de-excitation collisional rate for each
possible transition, the depolarizing collisional rate for each level, the
absorptivity and emissivity of the continuum at the wavelength of the permitted
transitions, and the density matrix and radiation field tensor components.

For the \ion{Ca}{2} atomic model with five bound levels considered here,
retaining all multipolar components would require $76$ independent
density matrix components and $45$ independent radiation field tensor
components. Together with the remaining atmospheric and atomic quantities,
this corresponds to $160$ double-precision numbers per spatial grid point, or
approximately $335$~MB for a single $512\times512$ horizontal plane.

As described in Section~\ref{SS-model}, the memory requirements can be
substantially reduced by neglecting multipolar components.
\cite{TrujilloManso1999} showed that neglecting tensor components with
rank larger than $2$ is an excellent approximation. Moreover, under the
typical conditions of the solar atmosphere, atomic orientation (components
with rank $1$) does not play a significant role in the polarization of the
emergent spectral line radiation \citep[][]{MansoTrujillo2003}.
Retaining only the rank-$0$ and rank-$2$ components leaves $20$
independent density matrix components and $30$ independent radiation field
tensor components. The total storage is then reduced to $89$
double-precision numbers per spatial grid point, corresponding to
approximately $187$~MB for each $512\times512$ horizontal plane.

In the domain decomposition used by PORTA, each CPU must have access
to at least five horizontal planes: three planes involved in the
short-characteristics formal solution and one ghost layer above and
below them. Consequently, for a horizontal grid of $512\times512$
points, each CPU requires approximately $933$~MB merely to store the
input and output atmospheric quantities associated with these planes.
Additional memory is required during the radiative transfer
calculations themselves.

Typically, nodes in supercomputers provide about $\sim2$~GB of memory
per CPU. Consequently, these memory requirements make calculations on
the native $1024\times1024$ horizontal grid of the EN model impractical
for the present full 3D polarized radiative transfer problem. We therefore
reduced its horizontal resolution by a factor of two, resulting in a
$512\times512$ grid with a horizontal spacing of $46.875$~km, as
described in Section~\ref{SS-model}.


\section{Selection of the height range}\label{A-zcut}

The column-by-column calculations performed with HanleRT were restricted
in height based on the $\log_{10}{\tau_{500}}$ scale and the temperature
stratification. At each spatial pixel, the top boundary was determined by
the more restrictive of the conditions $\log_{10}{\tau_{500}}>-9$ and the
first location at which the temperature falls below $40\,000$~K when
searching downward from the top of the atmosphere. Similarly, the bottom
boundary was determined by the more restrictive of the conditions
$\log_{10}{\tau_{500}}<1.3$ and the first location at which the
temperature falls below $11\,000$~K when searching upward from the bottom.
\gls*{prd} effects were neglected at depths with
$\log_{10}{\tau_{500}}>-1$.

The vertical extent of the 3D atmospheric models used in the PORTA
calculations was determined separately for each model. We first identified,
among all wavelengths included in the column-by-column calculations, the
maximum height at which the optical depth reaches unity. We then
determined the maximum value of $\log_{10}{\tau_{500}}$ at that height and
decreased it by $0.75$. Finally, among all atmospheric columns, we
selected the maximum height corresponding to this shifted value of
$\log_{10}{\tau_{500}}$ as the top boundary of the final 3D model. The
resulting QS model contains $512\times512\times559$ grid points and extends
vertically from approximately $-0.43$ to $10.7$~Mm. The resulting EN model
contains $512\times512\times524$ grid points and extends vertically from
approximately $-0.53$ to $9.9$~Mm.


\section{Angular and frequency discretization and computing time}
\label{A-quad_time}

We solve the 3D \gls*{rt} problem with the multilevel module of PORTA using
an angular quadrature with $8$ Gaussian nodes for the polar angle and $16$
trapezoidal nodes for the azimuth. For each transition, we use $111$
wavelength points. Of these, $79$ are equally spaced within approximately
$26$ Doppler widths from line center for the H and K lines and approximately
$12$ Doppler widths for the \gls*{ir} triplet. The remaining wavelength
points are logarithmically spaced out to approximately $820$ and $240$
Doppler widths from line center for the H and K lines and the \gls*{ir}
triplet, respectively. The reference Doppler width corresponds to a
temperature of $5\,000$~K. The angular and frequency quadratures were chosen
to provide adequate sampling while keeping the calculations computationally
feasible.

The calculations were performed on the General Partition of the
MareNostrum~5 supercomputer at the Barcelona Supercomputing Center, using
$80$ nodes. Each node has $112$ CPU cores. Because of the substantial memory
requirements of the calculations, not all available cores could be used
simultaneously. We used $4676$ cores for the QS model and $5241$ cores for
the EN model. Each iteration required approximately one hour of wall-clock
time for both models, corresponding to approximately $4650$ CPU-hours per
iteration ($8910$ counting idle cores) for the QS model and $5600$
CPU-hours ($9576$ counting idle cores) for the EN model.

We performed $111$ iterations for the QS model and $61$ iterations
for the EN model, reaching a \gls*{mrc} of
$8.5\cdot10^{-5}$ and $1.7\cdot10^{-4}$, respectively, for the
populations over all atomic levels and spatial grid points.


\section{Polarization noise}\label{A-noise}

\begin{figure}[htp]
\centering
\includegraphics[width=.47\textwidth]{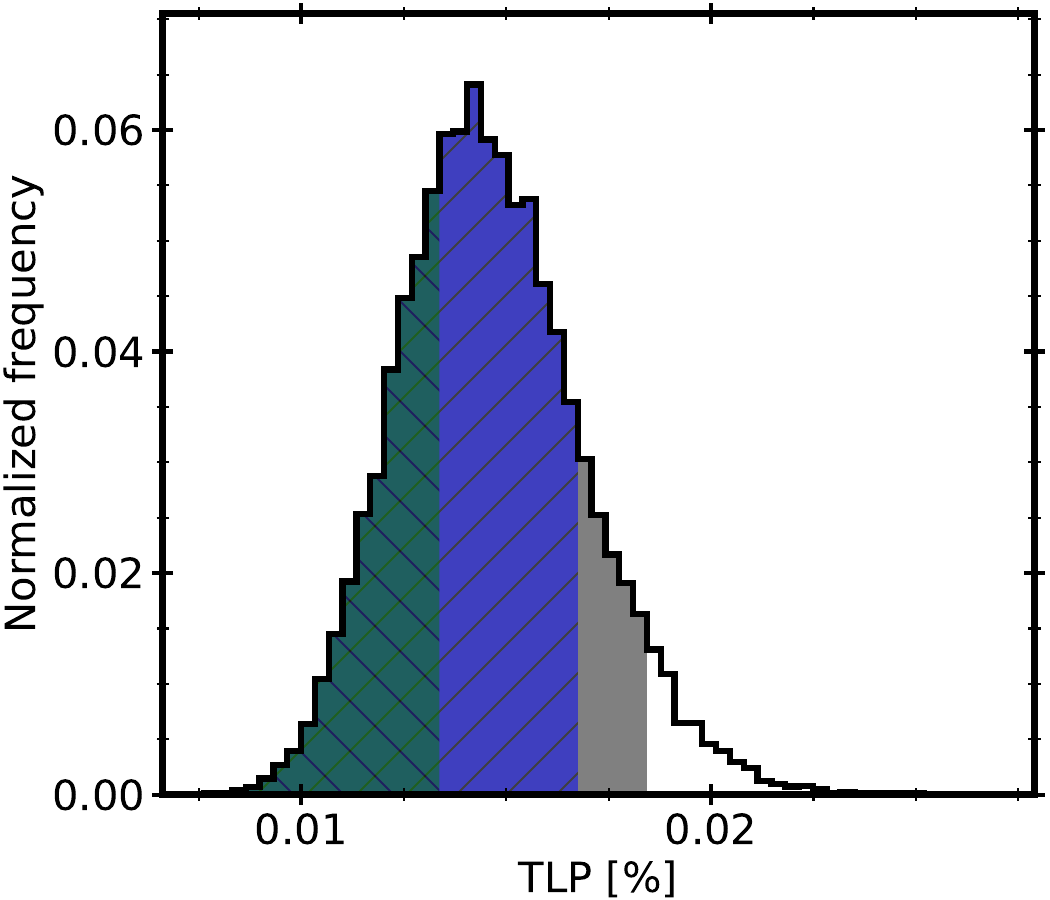}
\caption{Normalized histogram of the TLP values (Section~\ref{SS-SCIP})
obtained for the EN model when Stokes $Q$ and $U$ contain only Gaussian
noise with
$\sigma(\lambda)=0.0004\sqrt{I_{\rm c}}\sqrt{I(\lambda)}$, where
$I_{\rm c}$ is the continuum intensity at $8534$~\AA. The green hatched
area extends to $0.0137$~\% and contains $36.0$~\% of the noise-only
TLP values. The blue hatched area extends to $0.0171$~\% and contains
$86.2$~\% of the values, while the gray area extends to $0.0188$~\%
and contains $95.7$~\% of the noise-only distribution.}
\label{F-TLPnoise}
\end{figure}

In Section~\ref{SS-SCIP}, we degrade the synthetic Stokes profiles
to reproduce the main observational properties of the
\ion{Ca}{2} 8542~\AA\ line measurements obtained with SCIP and analyzed
by \cite{Kuboetal2026}. \citeauthor{Kuboetal2026} estimated a
polarimetric precision of $0.04$~\% in Stokes $Q$, $U$, and $V$
from continuum wavelengths. Because the 8542~\AA\ line is relatively
deep, adopting wavelength-independent noise with
$\sigma=0.0004\cdot I_{\rm c}$, with $I_{\rm c}$
the continuum intensity, could overestimate the photon noise around
the line core if photon statistics dominate the uncertainty.

Under the assumption that photon noise is dominant, its standard
deviation scales with the square root of the intensity. We therefore
adopt
\begin{equation}
\sigma(\lambda) = 0.0004\cdot I_{\rm c}\sqrt{\frac{I(\lambda)}{I_{\rm c}}}
 = 0.0004\sqrt{I_{\rm c}}\sqrt{I(\lambda)},
\label{E-sigma}
\end{equation}
where $I_{\rm c}$ is the continuum intensity at $8534$~\AA. Gaussian
noise with the wavelength-dependent standard deviation given by
Equation~\eqref{E-sigma} is added independently to the synthetic
Stokes $Q$, $U$, and $V$ profiles.

As described in Section~\ref{SS-SCIP}, we also calculate the TLP observable
following \cite{Kuboetal2026}. In contrast to the TCP, the TLP is
constructed from $\sqrt{Q^2+U^2}$ and is thus positive definite.
Consequently, zero-mean random noise in Stokes $Q$ and $U$ produces a positive
bias in the TLP. Averaging this quantity over wavelength does not remove
the bias, because the individual positive definite contributions do not
cancel. Thus, a nonzero TLP is obtained even when the input Stokes $Q$ and
$U$ profiles contain pure noise.

To characterize this bias and assess suitable detection thresholds, we took
the degraded emergent intensity of the EN model and generated Stokes $Q$ and
$U$ profiles consisting exclusively of Gaussian noise with
$\sigma(\lambda)=0.0004\sqrt{I_{\rm c}}\sqrt{I(\lambda)}$.
We then applied the same $2\times2$ spatial binning used in
Section~\ref{SS-SCIP} and calculated the TLP following exactly the same
procedure as for the synthetic polarization profiles. \frefb{F-TLPnoise}
shows the resulting noise-only TLP distribution.

\citeauthor{Kuboetal2026} adopted a threshold of approximately $0.0138$~\%,
obtained as $3\cdot 0.04/\sqrt{4}/\sqrt{19}$~\%, that is, three times
the estimated polarization precision in the continuum, reduced by the
number of spatial pixels and wavelength pixels included in the calculation
of the TLP. Applied to our synthetic noise model, a threshold of this
magnitude excludes only about $40$~\% of the noise-only TLP distribution
(the closely corresponding $0.0137$~\% value shown by the green region in
\fref{F-TLPnoise} contains $36.0$~\% of the distribution). This illustrates
that the statistical behavior of the TLP cannot be described by simply
reducing the continuum polarization noise by the square root of the number
of wavelength samples, because the TLP is constructed from a positive
definite quantity.

A threshold of $0.0188$~\%, on the other hand, encompasses $95.7$~\%
of the noise-only distribution and therefore provides a substantially
more conservative rejection of noise, but it also removes many of the
weaker intrinsic TLP signals in the synthetic maps. For the maps shown
in \fref{F-maps_TCP_TLP}, we therefore adopt the intermediate threshold
of $0.0170$~\%, close to the $0.0171$~\% value that encompasses $86.2$~\%
of the noise-only distribution shown in \fref{F-TLPnoise}. This choice
provides a practical compromise between rejecting noise-dominated values
and retaining weaker intrinsic signals. For the TLP histograms in
\fref{F-hist_deg}, where a more conservative statistical selection is
preferable, we instead use $0.0188$~\%, thereby excluding $95.7$~\% of
the synthetic noise-only distribution.

The precise correspondence between these synthetic thresholds and those
appropriate for the observations depends on the actual
wavelength-dependent noise properties of the SCIP data. In particular, 
the continuum polarization precision used to construct
Equation~\eqref{E-sigma} does not by itself determine the effective
noise around the 8542~\AA\ line core. The noise experiment presented
here is therefore intended to quantify the positive TLP bias for the
noise model adopted in our forward modeling, rather than to determine
a unique detection threshold for the observations.



\end{document}